\documentclass[aps,prb,superscriptaddress, twocolumn]{revtex4-2}

\usepackage{amsmath}
\usepackage{amssymb}
\usepackage{graphicx}
\usepackage{bm}
\usepackage{braket}
\usepackage{siunitx}
\usepackage{xcolor}
\definecolor{linkblue}{rgb}{0,0,0.65}
\usepackage[colorlinks=true,citecolor=linkblue]{hyperref}

\newcommand{\Tr}[1]{\mathrm{Tr}\!\left[#1\right]}

\begin{document}

\title{Amplifying propagating magnons with inverted magnetization} 

\author{Sanchar Sharma}
\affiliation{Departamento de Física Teórica de la Materia Condensada, Universidad Autónoma de Madrid, E-28049 Madrid, Spain}
\affiliation{Condensed Matter Physics Center (IFIMAC), Universidad Autónoma de Madrid, E-28049 Madrid, Spain}
\affiliation{Institute for Theoretical Physics, Utrecht University, Utrecht, The Netherlands}

\author{Artim L. Bassant}
\affiliation{Institute for Theoretical Physics, Utrecht University, Utrecht, The Netherlands}

\author{Rembert A. Duine}
\affiliation{Institute for Theoretical Physics, Utrecht University, Utrecht, The Netherlands}
\affiliation{Department of Applied Physics, Eindhoven University of Technology, P.O. Box 513, 5600 MB Eindhoven, The Netherlands}

\date{\today}

\begin{abstract}
To detect weak signals of magnons, they have to be amplified to rise above the noise floor of a detector. We propose to amplify propagating magnons in a waveguide using an inverted nanomagnet, whose magnetization is stabilized antiparallel to the applied field by a spin current. The negative-energy excitations around the inverted magnetization are called antimagnons. The coupling of magnons and antimagnons leads to amplification of magnons propagating through the nanomagnet. We derive the Heisenberg-Langevin equations of motion for this open quantum system. We find that the gain rises as the spin current is lowered towards the instability of the nanomagnet. The gain--bandwidth product is set by the antimagnon decay rate into the waveguide. The thermal noise of the waveguide is amplified together with the signal, and additionally, the antimagnons add noise that grows with the gain. Compared to a bare detector with a finite noise floor, the signal-to-noise ratio (SNR) improves when the detector noise exceeds the noise added by the antimagnons. For illustrative parameters at room temperature, the gain reaches several thousand, and the SNR improves for detectors with a noise above $\sim 5000$ magnons.
\end{abstract}

\maketitle

\section{Introduction}
\label{sec:intro}

Magnons carry and process information without moving charges, which makes them promising for transport free of Joule heating~\cite{Chumak2015,Serga2010,Cornelissen2015}. Scaling such devices down involves magnons at high wavevectors, which are typically harder to probe~\cite{Wojewoda2026}. A microwave antenna couples weakly to magnons with wavelengths shorter than its width~\cite{Mahmoud2020}. Brillouin light scattering (BLS) typically couples to wavevectors up to twice the photon momentum, and its sensitivity decreases with the wavevector below this limit~\cite{Sebastian2015,Wojewoda2024}. Nitrogen-vacancy magnetometry detects the stray field of the magnons, which decreases exponentially with the wavevector~\cite{Casola2018}. In each case, the signal weakens with increasing wavevector, and amplification is needed to bring it above the noise floor of the detector.

One way to amplify propagating magnons is to inject a spin current from an adjacent heavy metal via spin-orbit torques~\cite{Wang2011,Demidov2020}, which increases the magnon decay length. However, net gain is possible only at currents that also drive the magnetization into auto-oscillations~\cite{Merbouche2024}. Once the auto-oscillations saturate, the signal is attenuated by nonlinearities~\cite{Merbouche2024,Takana2026}. As we show below, this nonlinearity limit is avoided by inserting a nanomagnet between the spin current and the waveguide.

For a sufficiently large spin current, the magnetization of the nanomagnet is inverted, i.e., dynamically stabilized antiparallel to the applied field~\cite{Sun2000,Grollier2003,Harms2021,Kurebayashi2026}. The inverted state is a maximum of the magnetic energy, and its excitations lower the energy of the nanomagnet. These negative-energy excitations are called antimagnons~\cite{Harms2024}. They have been theorized to simulate exotic field-theoretic phenomena, including Hawking radiation~\cite{RoldanMolina2017}, the Schwinger effect~\cite{Adorno2024}, and the bosonic Klein paradox~\cite{Harms2022}. These phenomena underlie proposals for antimagnon-based amplifiers~\cite{Doornenbal2019,Bassant2025} and sources of long-range entanglement~\cite{Bassant2024,Kleinherbers2025}, and antimagnons have further been predicted to host novel topological states~\cite{Gunnink2023,Liu2025,GalvezPoblete2026}.

\begin{figure}[b]
	\includegraphics[width=\columnwidth]{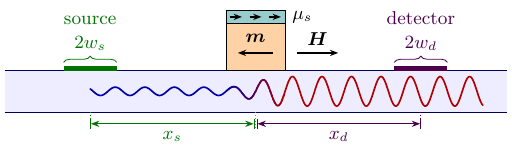}
	\caption{Schematic of the geometry. A magnetic particle sits at the origin on a one-dimensional magnon waveguide. A spin current from the metal on top holds its magnetization $\bm{m}$ antiparallel to the applied field $\bm{H}$. The arrows in the metal are the electron spins accumulated at the magnetic surface with the spin accumulation $\mu_s$, and the corresponding magnetic moments point opposite to them. A coherent source of length $2w_s$, at the distance $x_s$ from the particle, excites magnons (blue) that propagate towards the particle. The particle amplifies the magnons (red), and a detector of length $2w_d$, at the distance $x_d$, collects the signal.}
	\label{fig:geometry} 
\end{figure}

We propose to amplify magnons with antimagnons using the geometry of Fig.~\ref{fig:geometry}. A nanomagnet is held in the inverted state by a spin current and hosts the antimagnons. The magnons in a waveguide coupled to the nanomagnet are amplified. A localized coherent source excites magnons locally in the waveguide, e.g., by an optical pump or a nanoantenna. The magnons pass the nanomagnet, are amplified, and are then collected by a localized detector such as BLS. We keep the excitation and the detection abstract. The amplification process adds noise common to all phase-insensitive linear amplifiers~\cite{HausMullen1962,Caves1982,Clerk2010} and amplifies the waveguide noise. 

Amplification by antimagnons has been discussed for magnons~\cite{Harms2022} and phonons~\cite{Bassant2025} incident on an extended inverted film. In our setup, the inverted region is a small particle, which is expected to require a smaller current~\cite{Collet2016} and hence to produce less Joule heating. Since the waveguide carries no metal contact, its magnons are not driven towards auto-oscillation and stay in the linear regime. This avoids the nonlinear damping that limits amplification by spin-orbit torque in the waveguide itself~\cite{Merbouche2024,Takana2026}. The elements of the setup have been realized separately. The magnetization has been inverted by a spin current in metallic nanopillars~\cite{Ozyilmaz2003} and films~\cite{Kurebayashi2026}, and in insulating films~\cite{Karadza2026}. In the latter, antimagnons have been directly observed via BLS~\cite{Wang2026}. Nanowires dipolarly coupled to a YIG film emit spin waves into it~\cite{Wang2021}. Combining these elements into the setup of Fig.~\ref{fig:geometry} is thus within experimental reach.

Previous proposals have computed the gain of amplifiers based on antimagnons~\cite{Harms2022,Bassant2025}, albeit in a different geometry. However, gain alone does not make an amplifier useful. The thermal noise of the waveguide is amplified by the same gain as the signal, and thus the amplification does not improve the signal-to-noise ratio (SNR) for ideal detectors. In addition, the antimagnons radiate their own fluctuations into the waveguide as magnon--antimagnon pairs, which is a new source of noise. These fluctuations are enhanced by the injected spin current~\cite{Romling2026} and may exceed equilibrium bosonic fluctuations under the same conditions. We therefore judge the amplifier by the improvement of SNR when the detector has a finite noise floor. 

We find that the gain rises as the spin current is lowered towards the critical spin accumulation, below which the nanomagnet becomes unstable. The gain--bandwidth product is set by the rate of antimagnon decay into the waveguide. Approaching the critical spin accumulation also increases the antimagnon fluctuations. It turns out that the amplifier improves the SNR only when the detector noise exceeds the noise of the antimagnons, and lowers it otherwise. For noisy detectors, the improvement grows towards the critical spin accumulation until the added noise exceeds the detector noise, beyond which the improvement saturates. For the noisiest detectors, the improvement approaches the gain, which reaches several thousand at room temperature before the onset of nonlinear effects in the antimagnons, not considered here.

In Sec.~\ref{sec:picture}, we explain the physics of the amplifier and summarize the results without equations. In Sec.~\ref{sec:model}, we introduce the model. In Sec.~\ref{sec:open}, we treat the antimagnons as an open system and obtain their intrinsic linewidth and noise. In Sec.~\ref{sec:signal}, we solve the waveguide problem and obtain the gain and the added noise. In Sec.~\ref{sec:snr}, we define two figures of merit for the sensitivity, the improvement of the signal-to-noise ratio and the number of input magnons needed for unity SNR, and evaluate them for illustrative parameters. In Sec.~\ref{sec:discussion}, we summarize the results, discuss the limitations of the model, and give an outlook.

\section{Qualitative results}
\label{sec:picture}

In this section, we explain the physics of the amplifier and summarize our results qualitatively.

The magnetization of the nanomagnet is held antiparallel to the applied field, at the maximum of its magnetic energy. A deviation of the magnetization from this state lowers the energy, and its quantum, the antimagnon, carries a negative energy. The Gilbert damping, which relaxes a magnet towards its ground state, pulls the magnetization towards the applied field and thus creates antimagnons. The spin current counteracts the damping and annihilates antimagnons, at a rate that increases with the spin accumulation $\mu_s$. The spin accumulation can be built up, e.g., by a charge current in an adjacent heavy metal through the spin Hall effect~\cite{Bender2015}. The inverted state is stable above a threshold of $\mu_s$, and the lifetime of the antimagnons is highest close to this threshold.

Creating a magnon in the waveguide together with an antimagnon in the particle costs no energy, and the coupling between the two creates and annihilates such pairs. Since each pair adds an antimagnon, the coupling also destabilizes the inverted state and raises the spin current threshold of stability. A magnon arriving at the particle stimulates the creation of pairs, adding another magnon to the signal and an antimagnon to the particle. The antimagnons in turn stimulate the creation of further pairs, such that the signal and the antimagnons reinforce each other. This is the mechanism of a nondegenerate parametric amplifier, in which the antimagnon plays the role of the idler, and the amplification is phase-insensitive. 

An antimagnon stimulates more pairs the longer it lives. Thus, the gain is largest close to the threshold. Far above the threshold, the antimagnons decay quickly, and the gain tends to one. For the parameters chosen in Sec.~\ref{sec:snr:numbers}, the gain reaches about $4\times10^{3}$ at room temperature before the onset of nonlinearities in the magnetic particle (see Fig.~\ref{fig:sdet}).

The thermal magnons of the waveguide pass the particle together with the signal and are amplified by the same gain. The amplification of this noise thus leaves the SNR that a noiseless detector would measure unchanged. This is expected from information theory, since an amplifier processes the signal and its noise together, and cannot add information that is absent from its input. An amplifier is primarily useful to compensate for the technical noise present in a detector.

The antimagnons add noise of their own due to their radiation into the waveguide, spontaneous and stimulated. Close to the threshold, we find that this noise grows in proportion to the gain.

The particle thus improves the SNR when the detector noise exceeds the noise of the antimagnons. For a quieter detector, the added noise lowers the SNR close to the threshold. For a noisier one, the improvement grows as the threshold is approached and approaches the gain, until the added noise reaches the detector noise and the improvement saturates. For our parameters at room temperature, the particle improves the SNR at all spin accumulations above the threshold when the detector noise exceeds about $5000$ magnons (see Fig.~\ref{fig:sdet}).

We also characterize the sensitivity by the number $N^{*}$ of input magnons at which a single measurement has an SNR of one. A smaller signal can still be detected by averaging over repeated pulses. Without the particle, $N^{*}$ exceeds the detector noise. Close to the threshold, the gain lifts the signal above the detector noise, and $N^{*}$ falls far below it. For our parameters at room temperature, a detector with a noise of $10^{7}$ magnons gives $N^{*}\approx10^{7}$ without the particle, and $N^{*}\approx8\times10^{3}$ with it (see Fig.~\ref{fig:nstar300}).

At zero temperature, close to the threshold, the particle lowers $N^{*}$ to slightly above $2$, independently of the detector noise (see Fig.~\ref{fig:nstar0}). The factor of two comes from the particle radiating equally in both directions of the waveguide. For a chiral waveguide, $N^*$ would reach $1$ if the Gilbert damping is negligible. 

\section{Model}
\label{sec:model}

\begin{figure}[t]
	\includegraphics[width=\columnwidth]{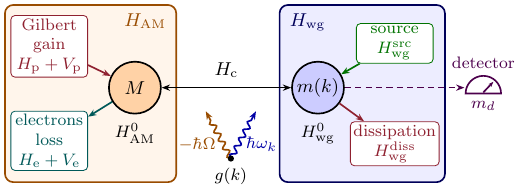}
	\caption{Schematic of the model, $H=H_{\rm AM}+H_{\rm wg}+H_{\rm c}$ [Eq.~\eqref{eq:Htot}]. The antimagnon block contains the mode $M$, with $H_{\rm AM}^{0}=-\hbar\Omega M^{\dagger}M$, coupled to two baths. The Gilbert damping acts as a gain for antimagnons, while the electrons in a heavy metal damp them. The waveguide block contains the magnons $m(k)$, the coherent source, and the dissipation of the waveguide. The coupling $H_{\rm c}$ creates and annihilates magnon--antimagnon pairs, with the amplitude $g(k)$. The detector reads the mode $m_d$ of the waveguide.} 
	\label{fig:model}
\end{figure}

We consider a magnetic waveguide coupled to a nanoscale magnetic particle (see Fig.~\ref{fig:geometry}), whose magnetization is held antiparallel to the applied field by a spin current. The total Hamiltonian is
\begin{equation}
	H = H_{\rm AM} + H_{\rm wg} + H_{\rm c},
	\label{eq:Htot}
\end{equation}
where $H_{\rm AM}$ contains the antimagnon mode together with its internal and electronic dissipation channels, $H_{\rm wg}$ the waveguide together with its dissipation, and $H_{\rm c}$ the coupling between the two (see Fig.~\ref{fig:model}). The antimagnon block is
\begin{equation}
	H_{\rm AM} = H_{\rm AM}^{0} + \sum_{b\in\{{\rm p},{\rm e}\}}\left( H_b + V_b \right),
	\label{eq:HAM}
\end{equation}
where $H_{\rm AM}^{0} = -\hbar\Omega\, M^{\dagger}M$ is the mode itself, with the annihilation operator $M$ satisfying $[M,M^{\dagger}]=1$, and $\Omega>0$, such that the frequency of the mode is negative. We assume that the particle is small enough for its Kittel mode to be spectrally isolated, such that its higher modes can be neglected. 

Inside the particle, Gilbert damping tries to destabilize the inverted state and thus acts as gain for the antimagnons. We model it as an abstract bosonic bath,
\begin{equation}
	\begin{aligned}
		H_{\rm p} &= \hbar \int d\omega\,\omega\,b_{\omega}^{\dagger} b_{\omega}, \\
		V_{\rm p} &= \hbar \int d\omega\,g_{\rm p}(\omega) M b_{\omega} + \text{h.c.},
	\end{aligned}
	\label{eq:Hp}
\end{equation}
where ``p'' stands for particle, $\omega$ runs over the positive frequencies of the bath with $[b_{\omega},b_{\omega'}^{\dagger}]=\delta(\omega-\omega')$, and $g_{\rm p}(\omega)$ is the coupling of the bath to the mode. 

The antimagnons are stabilized by the spin current. The Hamiltonian $H_{\rm e}$ of the electrons in the metal includes the electronic band structure as well as dissipation. We leave its explicit form unspecified, and we specify the electron correlators in Sec.~\ref{sec:open:ebath}. The electronic coupling to the antimagnons is written as
\begin{equation}
	V_{\rm e} = \hbar \int d\alpha\,d\beta \left( g_{\alpha\beta}f_{\alpha}^{\dagger}f_{\beta}M^{\dagger} + \text{h.c.} \right),
	\label{eq:He}
\end{equation}
with ``e'' for electrons. $f_{\alpha}$ is the annihilation operator for the electrons with $\alpha$ a composite index of spin and wavevector. They satisfy $\{f_{\alpha},f_{\beta}^{\dagger}\} = \delta(\alpha,\beta)$. We write $\int d\alpha$ for the sum over the spins and the integral over the wavevectors. Creating an antimagnon raises $S_p^z$ of the particle. Thus, $g_{\alpha\beta}$ is nonzero only for $\alpha$ down and $\beta$ up, and $g_{\alpha\alpha}=0$. 

The waveguide is given by the Hamiltonian $H_{\rm wg} = H_{\rm wg}^0 + H_{\rm wg}^{\rm diss} + H_{\rm wg}^{\rm src}(t)$. The conservative part is
\begin{equation}
	H_{\rm wg}^{0} = \hbar\int dk\,\omega_k\, m^{\dagger}(k)m(k),
\end{equation}
where $\omega_k$ are the resonance frequencies, and the magnon annihilation operators satisfy $[m(k),m^{\dagger}(k')] = \delta(k-k')$. We have assumed a single-mode waveguide for simplicity, although our results can be generalized to a multi-mode waveguide. The term $H_{\rm wg}^{\rm diss}$ describes the dissipation of the waveguide, which we do not specify. Instead, we add a decay term with rate $\kappa_k$ for the traveling magnons to the equations of motion [see Sec.~\ref{sec:signal:gain}].

Three localized objects sit on the waveguide: the particle at $x=0$, a source at $-x_s<0$, and a detector at $x_d>0$ (see Fig.~\ref{fig:geometry}). The source is coherent, of half-length $w_s$, and drives the waveguide at the frequency $\Omega+\Delta$ for a duration $t_{\rm in}$,
\begin{equation}
	H_{\rm wg}^{\rm src}(t) = \hbar\mathcal{E}^{*}e^{i\left( \Omega+\Delta \right)t}\int dx\,\phi_s^*(x+x_s)\,m(x) + \text{h.c.},
	\label{eq:src}
\end{equation}
for $0<t<t_{\rm in}$, and $H_{\rm wg}^{\rm src}=0$ otherwise. Such localized sources can be implemented by radiofrequency nanoantennas~\cite{Mahmoud2020} or optical photons~\cite{Simic2020}. Here, $\mathcal{E}$ is the amplitude of the drive, which has the dimensions of a frequency, and the profile is normalized, $\int dx\,|\phi_s(x)|^{2}=1$. We use $m(x) = \int dk\,e^{ikx}m(k)/\sqrt{2\pi}$ throughout, and a function and its transform carry the same symbol. Furthermore, $\Phi_s(k) = \phi_s(k)e^{ikx_s}$ is the transform of the shifted profile $\phi_s(x+x_s)$.

The coupling between the waveguide and the nanomagnet is given by
\begin{equation}
	H_{\rm c} = \hbar \int dk\,\left( g(k)\, m^{\dagger}(k) M^{\dagger} + \text{h.c.} \right),
    \label{eq:Hc}
\end{equation}
where $g(k)$ is the coupling to the mode $k$. This is the leading energy-conserving coupling term, because the frequencies of magnons are positive and those of antimagnons negative. We have ignored terms like $m(k) M^{\dagger}$ due to the rotating-wave approximation.

The output is read by a detector of half-length $w_d$ at $x_d$, with a normalized profile $\phi_d$,
\begin{equation}
	m_d = \int dx\,\phi_d^{*}(x-x_d)\,m(x) = \int dk\,\Phi_d^{*}(k)\,m(k),
	\label{eq:mobs}
\end{equation}
with $\Phi_d(k) = \phi_d(k)e^{-ikx_d}$. The normalization $\int dx|\phi_d|^{2}=1$ gives $[m_d,m_d^{\dagger}]=1$, and $m_d$ is the annihilation operator of a single mode.

Throughout the analysis, we work in the frame generated by
\begin{equation}
	H_{\rm rot} = H_{\rm AM}^{0} + \hbar\Omega\int dk\,m^{\dagger}(k)m(k) + H_{\rm p} + H_{\rm e},
	\label{eq:H0}
\end{equation}
with the evolution operator $\mathcal{U}_0(t) = e^{-iH_{\rm rot}t/\hbar}$. $H_{\rm rot}$ is nearly the uncoupled part of the Hamiltonian. The choice of a common frame $\Omega$ for the magnons $m(k)$ instead of their frequencies $\omega_k$ simplifies the position-space expressions in the derivations. Through the source, $H$ depends on time. Its evolution operator $\mathcal{U}(t)$ satisfies $i\hbar\,\dot{\mathcal{U}}(t) = H(t)\,\mathcal{U}(t)$, with $\mathcal{U}(t_0)=\mathcal{U}_0(t_0)$ at a preparation time $t_0$ long before the pulse. We use two evolutions, distinguished by their accent,
\begin{equation}
	\begin{aligned}
		\overline{X}(t) &= \mathcal{U}_0^{\dagger}(t)\,X\,\mathcal{U}_0(t), \\
		\tilde{X}(t) &= \mathcal{U}_{\rm rot}^{\dagger}(t)\,X\,\mathcal{U}_{\rm rot}(t),
	\end{aligned}
	\label{eq:tildedef}
\end{equation}
for arbitrary operators $X$, where $\mathcal{U}_{\rm rot}(t) = \mathcal{U}_0^{\dagger}(t) \mathcal{U}(t)$, such that $\mathcal{U}_{\rm rot}(t_0)=1$. A bar denotes evolution under $H_{\rm rot}$ alone, applied to a Schr\"odinger operator. A tilde denotes the full evolution under $H$ in this frame. The effective Hamiltonian of the bath couplings in this frame is given in App.~\ref{app:eom} [see Eq.~\eqref{eq:Hintrot}].

\section{Antimagnons}
\label{sec:open}

In this section, we derive the equation of motion for the antimagnons. We trace out the internal and the electronic baths, obtaining the antimagnons' intrinsic linewidth and noise. The coupling to the waveguide is treated in Sec.~\ref{sec:signal}. We state the results in Sec.~\ref{sec:open:collect}, and derive them in Secs.~\ref{sec:open:general}--\ref{sec:open:ebath}. Throughout this section, $b\in\{{\rm p},{\rm e}\}$.

\subsection{Intrinsic linewidth and noise}
\label{sec:open:collect}

In the next subsections, we discuss how to trace out the two baths assuming Markovianity, and here we state the results. We find the equation of motion of the antimagnons,
\begin{equation}
	\frac{d\tilde M}{dt} = -\frac{\Gamma_{\rm int}}{2}\tilde M - N_{\rm int}(t) - i\int dk\,g(k)\,\tilde m^{\dagger}(k,t),
	\label{eq:EOMint}
\end{equation}
with terms defined as follows. The last term comes from the waveguide coupling $H_{\rm c}$. The Gilbert damping of the particle acts as a gain for the antimagnons, with the rate $\gamma_{\rm p}$ given by the Gilbert linewidth of the particle. The electrons of the metal damp the antimagnons at the rate $\gamma_{\rm e} = \alpha_{\rm sp}(\mu_s-\Omega)$, where $\alpha_{\rm sp}$ is the spin-pumping linewidth enhancement. The intrinsic rate $\Gamma_{\rm int} = \gamma_{\rm e}-\gamma_{\rm p}$ is the net decay rate of the antimagnons without the waveguide, and it increases with $\mu_s$.

The intrinsic noise $N_{\rm int} = N_{\rm e}+N_{\rm p}$ is the sum of the noise of the two baths. It satisfies
\begin{equation}
	\begin{aligned}
		\left[ N_{\rm int}(t),N_{\rm int}^{\dagger}(t') \right] &= \Gamma_{\rm int}\,\delta(t-t'), \\
		\left\langle N_{\rm int}^{\dagger}(t')N_{\rm int}(t) \right\rangle &= \Gamma_{\rm int}n_{\rm int}\,\delta(t-t'),
	\end{aligned}
	\label{eq:Nintmain}
\end{equation}
with the intrinsic antimagnon occupation
\begin{equation}
	n_{\rm int} = \frac{\gamma_{\rm e}n_{\rm e} + \gamma_{\rm p}\left( n_{\rm p}+1 \right)}{\gamma_{\rm e} - \gamma_{\rm p}}.
	\label{eq:nint}
\end{equation}
Here, $n_{\rm p}$ is the bosonic occupation at the frequency $\Omega$ at the temperature $T_{\rm p}$ of the Gilbert bath, and $n_{\rm e}$ that at the frequency $\mu_s-\Omega$ at the electron temperature $T_{\rm e}$. Eq.~\eqref{eq:nint} agrees with the occupation of an isolated inverted magnet at any temperature~\cite{Romling2026}.

In the classical regime, $\hbar(\mu_s-\Omega) \ll k_BT_{\rm e}$ and $\hbar\Omega\ll k_BT_{\rm p}$,
\begin{equation}
	n_{\rm int} \simeq \frac{k_B}{\hbar\,\Gamma_{\rm int}}\left( \alpha_{\rm sp}T_{\rm e}+\frac{\gamma_{\rm p}}{\Omega}T_{\rm p} \right).
	\label{eq:nintclassical}
\end{equation}
In this case, $n_{\rm int}$ depends on $\mu_s$ only through $\Gamma_{\rm int}$, and decreases as $\mu_s$ is raised.

Reaching a nearly perfectly inverted magnetization with $n_{\rm int} \ll 1$ requires $\mu_s - \Omega \gg k_BT_{\rm e}/\hbar$ and $\gamma_{\rm p} k_B T_{\rm p} \ll \alpha_{\rm sp} \hbar\Omega (\mu_s - \Omega)$. The former condition is expected to be hard to reach because both $\mu_s$ and $T_{\rm e}$ scale with the input current.

At zero temperature, $n_{\rm e}$ and $n_{\rm p}$ vanish, and Eq.~\eqref{eq:nint} gives $n_{\rm int} = \gamma_{\rm p}/\Gamma_{\rm int}$. This can be understood as follows. The Gilbert bath is a gain channel for the antimagnons, and its spontaneous emission populates the mode at zero temperature. $\Gamma_{\rm int}$ is the net damping of the antimagnons. Thus, the steady-state occupation is set by the ratio of the two rates.

\subsection{General dissipation}
\label{sec:open:general}

Both bath couplings have the form $V_b = \hbar(M^{\dagger}O_b + MO_b^{\dagger})$ for a bath operator $O_b$. As the operators of different channels commute, the equation of motion of $\tilde M$ is a sum over channels,
\begin{equation}
	\frac{d\tilde{M}}{dt} = \sum_{b}\mathcal{L}_{b}(t) - i\int dk\,g(k)\,\tilde m^{\dagger}(k,t),
	\label{eq:channelsum}
\end{equation}
where each bath contributes one Langevin term $\mathcal{L}_{b}$, which carries the damping of that channel together with its noise. The waveguide enters through the last term of Eq.~\eqref{eq:channelsum}, which comes from $H_{\rm c}$ and is stationary in the rotating frame. Eliminating the bath operators from the Heisenberg equations [see Eqs.~\eqref{eq:Oexact} and \eqref{eq:memory}], we obtain
\begin{multline}
	\mathcal{L}_{b}(t) = -N_b(t) \\
	{}- \int_{t_0}^{t}dt' \left[ \tilde{J}_b(t,t')\,\tilde{M}^{\dagger}(t') + \tilde{K}_b(t,t')\,\tilde{M}(t') \right],
	\label{eq:EOMexact}
\end{multline}
where the noise operator is
\begin{equation}
	N_b(t) = i\,\overline{O}_{b}(t)\,e^{-i\Omega t},
	\label{eq:Nmain}
\end{equation}
and the memory kernels are
\begin{equation}
	\begin{aligned}
		K_b(t,t') &= \left[ \overline{O}_{b}(t), \overline{O}_{b}^{\dagger}(t') \right] e^{-i\Omega(t-t')}, \\
		J_b(t,t') &= \left[ \overline{O}_{b}(t), \overline{O}_{b}(t') \right] e^{-i\Omega(t+t')}.
	\end{aligned}
	\label{eq:kernels}
\end{equation}
On a two-time kernel $X(t,t')$, the tilde acts on the second time argument, i.e., $\tilde{X}(t,t')$ is given by Eq.~\eqref{eq:tildedef} at time $t'$ with $X(t,t')$ in place of $X$. Eq.~\eqref{eq:EOMexact} holds for an arbitrary bath state and coupling strength.

The kernels also provide the noise commutators,
\begin{equation}
	\begin{aligned}
		\left[ N_b(t),N_b^{\dagger}(t') \right] &= K_b(t,t'), \\
		\left[ N_b(t),N_b(t') \right] &= -J_b(t,t').
	\end{aligned}
	\label{eq:noisecomm}
\end{equation}
This is a fluctuation--dissipation relation in the form of an operator identity. It does not require the bath to be in equilibrium, and thus it applies to the driven electron bath as well. 

We take the initial state to be separable for concreteness, although the results below do not depend on the initial antimagnon state. For a bath's density matrix $\rho_b$, the noise correlators are
\begin{equation}
	\left\langle N_{b}^{\dagger}(t')N_{b}(t) \right\rangle = \Tr{\overline{O}_{b}^{\dagger}(t')\,\overline{O}_{b}(t)\,\rho_{b}}\,e^{-i\Omega(t-t')}.
	\label{eq:noisecorrgen}
\end{equation}

The two baths of Secs.~\ref{sec:open:pbath} and \ref{sec:open:ebath} are stationary, i.e., $K_b(t,t')$ is a function of $s\equiv t-t'$, and satisfy $J_b = 0$. We take the Markovian approximation, i.e., we replace $\tilde M(t-s)\to\tilde M(t)$ under the memory integral. Since $K_b^{*}(-s) = K_b(s)$, the real part of $K_b$ is even in $s$. Thus, the half-line integral splits into a rate and a frequency shift. Absorbing the shift into $\Omega$, we get the Langevin term
\begin{equation}
	\mathcal{L}_b(t) = -N_b(t) - \frac{\Gamma_b}{2}\tilde M(t),
	\label{eq:Lmarkov}
\end{equation}
where the rate of channel $b$ is
\begin{equation}
	\Gamma_b = \int_{-\infty}^{\infty}ds\,K_b(s),
	\label{eq:markov}
\end{equation}
and the noise commutator becomes $[N_b(t),N_b^{\dagger}(t')] \approx \Gamma_b\delta(t-t')$. Since the operators of the two channels commute, the noise commutators between different baths vanish.

\subsection{Gilbert damping}
\label{sec:open:pbath}

For the bosonic bath internal to the particle, $O_{\rm p} = \int d\omega\,g_{\rm p}^{*}(\omega)b_{\omega}^{\dagger}$, with the free evolution $\overline{O}_{\rm p}(t) = \int d\omega\,g_{\rm p}^{*}(\omega)b_{\omega}^{\dagger}e^{i\omega t}$. Since $O_{\rm p}$ contains only creation operators, $J_{\rm p}=0$, and the kernel is a $c$-number,
\begin{equation}
	K_{\rm p}(s) = -\int d\omega\, \left| g_{\rm p}(\omega) \right|^{2} e^{-i(\Omega-\omega)s}.
	\label{eq:Kp}
\end{equation}
The rate of Eq.~\eqref{eq:markov} is then
\begin{equation}
	\int ds\,K_{\rm p}(s) = -2\pi\left| g_{\rm p}(\Omega) \right|^{2} \equiv -\gamma_{\rm p}.
	\label{eq:gammap}
\end{equation}
We identify $\gamma_{\rm p}$ with the Gilbert linewidth of the particle. 

Since $K_{\rm p}$ is the Fourier transform of $|g_{\rm p}(\omega)|^{2}$, it is nonzero only for $|s|\lesssim1/W_{\rm p}$, where $W_{\rm p}$ is the scale over which $|g_{\rm p}|^{2}$ varies about $\Omega$. We assume $\gamma_{\rm p}\ll W_{\rm p}$, such that the Markovian step of Sec.~\ref{sec:open:general} holds for this bath. We also assume $\Gamma\ll W_{\rm p}$, such that $|g_{\rm p}|^{2}$ is flat over the band of the response.

We take the bath in a Gibbs state at temperature $T_{\rm p}$. Under the same approximation, and for $\Gamma\ll\Omega$ (App.~\ref{app:pbath}), we find
\begin{equation}
	\begin{aligned}
		\braket{N_{\rm p}^{\dagger}(t')N_{\rm p}(t)} &\approx \gamma_{\rm p}\left( n_{\rm p}+1 \right)\delta(t-t'), \\
		\braket{N_{\rm p}(t)N_{\rm p}^{\dagger}(t')} &\approx \gamma_{\rm p}\,n_{\rm p}\,\delta(t-t'),
	\end{aligned}
	\label{eq:Npcorr}
\end{equation}
where $n_{\rm p} = n_B(\Omega,T_{\rm p})$, and $n_B(\omega,T) = [e^{\hbar\omega/k_BT}-1]^{-1}$ is the Bose function. Compared with a damped mode, the normally ordered correlator carries $n_{\rm p}+1$. Thus, the spontaneous part survives at $T_{\rm p}=0$.

\subsection{Electron bath}
\label{sec:open:ebath}

For the electronic bath, $O_{\rm e} = \int d\alpha\,d\beta\,g_{\alpha\beta}f_{\alpha}^{\dagger}f_{\beta}$, with $g_{\alpha\beta}$ of Eq.~\eqref{eq:He}. To obtain the electron correlators, we use the Kubo--Martin--Schwinger condition~\cite{Kubo1957,MartinSchwinger1959},
\begin{equation}
	\begin{aligned}
		\left\langle \overline{f}_{\alpha}^{\dagger}(t')\overline{f}_{\alpha}(t) \right\rangle &= \int d\varepsilon\,A_{\alpha}(\varepsilon)\,n_{\sigma_{\alpha}}(\varepsilon)\,e^{-i\varepsilon(t-t')}, \\
		\left\langle \overline{f}_{\alpha}(t)\overline{f}_{\alpha}^{\dagger}(t') \right\rangle &= \int d\varepsilon\,A_{\alpha}(\varepsilon)\left[ 1-n_{\sigma_{\alpha}}(\varepsilon) \right] e^{-i\varepsilon(t-t')},
	\end{aligned}
	\label{eq:elcorrmain}
\end{equation}
which are diagonal in $\alpha$. Eq.~\eqref{eq:elcorrmain} defines the spectral weight $A_{\alpha}$ of the single-particle state $\alpha$, common to both orderings and normalized as $\int d\varepsilon\,A_{\alpha}(\varepsilon)=1$. We characterize the $A_{\alpha}$ by the common scale $\kappa_{\rm el}$ on which they vary. This form assumes the random-phase approximation to eliminate the inter-mode scattering.

Further, we assume that the electrons are in the spin-resolved Gibbs state,
\begin{equation}
	\rho_{\rm e} \propto \exp\left[ -\beta_{\rm e}\left( H_{\rm e}/\hbar - \mu_{\uparrow}N_{\uparrow} - \mu_{\downarrow}N_{\downarrow} \right) \right],
	\label{eq:ggibbs}
\end{equation}
with $\beta_{\rm e}\equiv\hbar/k_BT_{\rm e}$. Each spin species is thermal at a common temperature $T_{\rm e}$, and the spin accumulation $\mu_s = \mu_{\downarrow} - \mu_{\uparrow}$ measures the departure from equilibrium. The occupations are
\begin{equation}
	n_{\sigma}(\varepsilon) = n_F\!\left( \varepsilon-\mu_{\sigma},T_{\rm e} \right),
	\label{eq:fermimain}
\end{equation}
where $n_F$ is the Fermi distribution function.

We assume that the electrons dissipate fast, $\kappa_{\rm el}\gg\Omega$. We replace the operator kernel by its average, $K_{\rm e}(t,t')\to\braket{K_{\rm e}(t,t')}$, which is justified by coarse-graining in time [see Eq.~\eqref{eq:Keav}]. Although the standard deviation of $K_{\rm e}$ is comparable to its mean, averaging over a window $\Delta t$ leaves the mean unchanged and reduces the standard deviation to $(\kappa_{\rm el}\Delta t)^{-1/2}$ of the mean. The antimagnons do not resolve the coarse-graining provided $\gamma_{\rm e}\Delta t\ll1$, with $\gamma_{\rm e}$ the electronic rate of Eq.~\eqref{eq:gammae-main}. A window with $\kappa_{\rm el}^{-1}\ll\Delta t\ll\gamma_{\rm e}^{-1}$ exists since $\kappa_{\rm el}\gg\Omega\gg\gamma_{\rm e}$.

Evaluating the mean by a Wick contraction (App.~\ref{app:electrons}), we find
\begin{equation}
	\braket{K_{\rm e}(s)} = \int d\varepsilon\,d\omega\,\mathcal{R}(\varepsilon,\omega)\left[ n_{\downarrow}(\varepsilon)-n_{\uparrow}(\varepsilon-\omega) \right]e^{-i(\Omega-\omega)s},
	\label{eq:Kemain}
\end{equation}
where the sums over states reduce to the energy-resolved spin-flip emission rate
\begin{equation}
	\mathcal{R}(\varepsilon,\omega) = \int d\alpha\,d\beta\,\left| g_{\alpha\beta} \right|^{2} A_{\alpha}(\varepsilon)A_{\beta}(\varepsilon-\omega).
	\label{eq:calR}
\end{equation}
By a Wick contraction, we find $\braket{J_{\rm e}}=0$, since it carries the product $g_{\alpha\beta}g_{\beta\alpha}$ and the scattering runs from up-spin to down-spin. For elliptically polarized antimagnons, this selection rule would break.

Integrating over $s$ sets $\omega = \Omega$. The occupation difference is then confined to a window $\max(k_BT_{\rm e}/\hbar,|\mu_s-\Omega|)$ about the Fermi level. We assume that $\mathcal{R}$ varies on the band scale, much wider than this window, such that $\mathcal{R}(\varepsilon,\Omega)\to\mathcal{R}(\varepsilon_F,\Omega)$. Using
\begin{equation}
	\int d\varepsilon\,\left[ n_F(\varepsilon-a,T)-n_F(\varepsilon,T) \right] = a,
	\label{eq:areamain}
\end{equation}
which holds for the Fermi function at any temperature, we obtain the electronic rate
\begin{equation}
	\gamma_{\rm e} = 2\pi\mathcal{R}(\varepsilon_F,\Omega)\left( \mu_s-\Omega \right) \equiv \alpha_{\rm sp}\left( \mu_s-\Omega \right).
	\label{eq:gammae-main}
\end{equation}
We identify $\alpha_{\rm sp}$ with the linewidth enhancement measured in spin pumping. The electron bath enters Eq.~\eqref{eq:markov} with $\Gamma_b \rightarrow +\gamma_{\rm e}$. Thus, for $\mu_s > \Omega$ the electrons damp the antimagnons.

The noise correlators follow from the same Wick contraction, 
\begin{equation}
	\begin{aligned}
		\braket{N_{\rm e}^{\dagger}(t')N_{\rm e}(t)} &\approx \gamma_{\rm e}\,n_{\rm e}\,\delta(t-t'), \\
		\braket{N_{\rm e}(t)N_{\rm e}^{\dagger}(t')} &\approx \gamma_{\rm e}\left( n_{\rm e} + 1 \right)\delta(t-t'),
	\end{aligned}
	\label{eq:Necorrmain}
\end{equation}
where $n_{\rm e} \equiv n_B(\mu_s-\Omega,T_{\rm e})$. Thus, the electron bath acts on the antimagnons as a thermal bath with the effective quantum $\hbar(\mu_s-\Omega)$ in place of $\hbar\Omega$. For a magnet in its ground state, the same rate and occupation follow with $\Omega-\mu_s$ in place of $\mu_s-\Omega$~\cite{Bender2012}. The channel is cold, $n_{\rm e}\ll1$, for $\hbar(\mu_s-\Omega)\gg k_BT_{\rm e}$. The orderings are those of a damped mode, opposite to those of the internal bath in Eq.~\eqref{eq:Npcorr}, as expected for this channel.

Inserting Eq.~\eqref{eq:Lmarkov} for the two baths into Eq.~\eqref{eq:channelsum}, with $\Gamma_b\to-\gamma_{\rm p}$ and $+\gamma_{\rm e}$, we obtain Eq.~\eqref{eq:EOMint}. The commutators of $N_{\rm p}$ and $N_{\rm e}$ add up to the first line of Eq.~\eqref{eq:Nintmain}. Adding the normally ordered correlators of Eqs.~\eqref{eq:Npcorr} and \eqref{eq:Necorrmain}, we obtain the second line, with $n_{\rm int}$ of Eq.~\eqref{eq:nint}.

\section{Signal amplification}
\label{sec:signal}

In this section, we compute the number of source magnons that the detector measures. This gives us the gain and the added noise due to the amplification depicted in Fig.~\ref{fig:response}.

The detector measures $\tilde m_d(t)$ during the pulse, and we take its component at the drive frequency,
\begin{equation}
	m_{\rm obs} = \mathfrak{N}\int_0^{t_{\rm in}}dt\,e^{i\Delta t}\,\tilde m_d(t),
	\label{eq:mobsmeas}
\end{equation}
where the real constant $\mathfrak{N}$ is fixed by $[m_{\rm obs},m_{\rm obs}^{\dagger}]=1$. Thus, $m_{\rm obs}$ is the mode of the waveguide at the frequency $\Omega+\Delta$ that lasts for the pulse. For a detector selective in wavevector, $\mathfrak{N}$ is the same with and without the particle (App.~\ref{app:selective:measured}). The signal reaches the detector after it propagates from the source. We neglect this delay, which we assume to be short compared with $t_{\rm in}$.

The Markovian equation of motion, Eq.~\eqref{eq:EOMint}, is linear. Thus, the observed magnon number $S_m = \braket{m_{\rm obs}^{\dagger}m_{\rm obs}}$ is a sum of a signal and a noise term,
\begin{equation}
	S_m = \mathfrak{N}^{2}\left| \mathcal{E} \right|^{2}t_{\rm in}^{2}\left| G(\Delta) \right|^{2} + S_N,
	\label{eq:structure}
\end{equation}
where $G(\Delta)$ is the response of the detector to the drive, and $S_N$ the number of noise magnons in $m_{\rm obs}$. Eq.~\eqref{eq:structure} requires a pulse long compared with the response time of the particle and the times of flight (Sec.~\ref{sec:signal:gain}).

The response $G$ contains the widths $w_s$ and $w_d$ of the source and the detector, the distance traveled, and the attenuation along the waveguide, all of which are present without the particle. We therefore compare with the bare waveguide, which has the same source, detector, and pulse, and the pair coupling switched off, $g(k)=0$. Its observed number is
\begin{equation}
	S_m^0 = \mathfrak{N}^{2}\left| \mathcal{E} \right|^{2}t_{\rm in}^{2}\left| G^0(\Delta) \right|^{2} + S_N^0.
\end{equation}
We define the gain $\mathcal{G}$ and the added noise $\mathcal{S}_N$ by
\begin{equation}
	\begin{aligned}
		\mathcal{G}(\Delta) &= \frac{G(\Delta)}{G^0(\Delta)}, \\
		\mathcal{S}_N &= S_N - S_N^0.
	\end{aligned}
	\label{eq:gaindef}
\end{equation}
The bare waveguide has $\mathcal{G}=1$ and $\mathcal{S}_N=0$. Thus, $|\mathcal{G}|^{2}>1$ is the amplification due to the particle, and $\mathcal{S}_N$ is the noise that the particle adds at the detector. The added noise includes the part of the noise of the bare waveguide that the particle amplifies.

\subsection{Gain and noise}
\label{sec:signal:gain}

\begin{figure}[t]
	\includegraphics[width=\columnwidth]{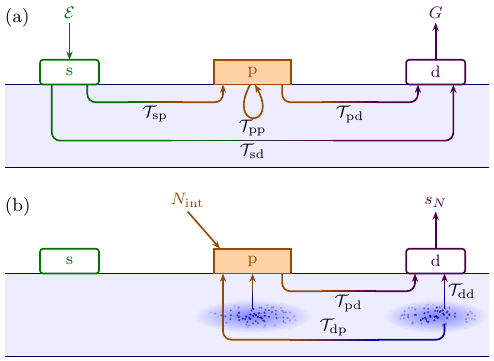}
	\caption{Amplification of the signal (a) and the added noise (b) at the detector, drawn as routes along the waveguide between the source s, the particle p, and the detector d. Each arrow is labeled by its response function of Eq.~\eqref{eq:Tdef-main}. (a) Gain. The drive $\mathcal{E}$ reaches the detector directly through $\mathcal{T}_{\rm sd}$, as in the bare waveguide, and through the antimagnons by $\mathcal{T}_{\rm sp}$ and $\mathcal{T}_{\rm pd}$. The route through the antimagnons is the amplification by the particle, and the two routes together give the response $G$ of Eq.~\eqref{eq:gain}. The loop $\mathcal{T}_{\rm pp}$ is the antimagnon self-energy due to the waveguide. (b) Noise. The intrinsic noise $N_{\rm int}$ and the noise of the waveguide near the particle (blue cloud) drive the antimagnons, which radiate to the detector through $\mathcal{T}_{\rm pd}$. The noise of the waveguide near the detector reaches it directly through $\mathcal{T}_{\rm dd}$, as in the bare waveguide, and after a round trip through the particle by $\mathcal{T}_{\rm dp}$ and $\mathcal{T}_{\rm pd}$. The routes through the particle give the added noise of Eq.~\eqref{eq:SN}.}
	\label{fig:response}
\end{figure}

The damping of the waveguide, left as $H_{\rm wg}^{\rm diss}$ in Sec.~\ref{sec:model}, is added at the level of the equations of motion. Each traveling magnon decays at the rate $\kappa_k$ against a white noise $N_{\rm wg}(k,t)$ with
\begin{equation}
	\begin{aligned}
		\left[ N_{\rm wg}(k,t),N_{\rm wg}^{\dagger}(k',t') \right] &= \kappa_k\,\delta(k-k')\,\delta(t-t'), \\
		\langle N_{\rm wg}^{\dagger}(k,t)N_{\rm wg}(k',t')\rangle &= \kappa_k n_k\,\delta(k-k')\,\delta(t-t'),
	\end{aligned}
\end{equation}
where $n_k = n_B(\omega_k,T_{\rm w})$ is the thermal occupation of the waveguide at the temperature $T_{\rm w}$. The equations of motion are 
\begin{equation}
	\begin{aligned}
		\frac{d\tilde m(k)}{dt} &= -i\left( \omega_k-\Omega \right)\tilde m(k) - \frac{\kappa_k}{2}\tilde m(k) - ig(k)\tilde M^{\dagger} \\
		&\quad {}- N_{\rm wg}(k) - i\mathcal{E}\,\Phi_s(k)\,e^{-i\Delta t}, \\
		\frac{d\tilde M^{\dagger}}{dt} &= -\frac{\Gamma_{\rm int}}{2}\tilde M^{\dagger} + i\int dk\,g^{*}(k)\,\tilde m(k) - N_{\rm int}^{\dagger}(t).
	\end{aligned}
	\label{eq:langevinpair}
\end{equation}
In the first line, $\Phi_s(k)$ is the profile of the source placed at $-x_s$, introduced below Eq.~\eqref{eq:src}, and the drive term is present for $0<t<t_{\rm in}$. The second line is Eq.~\eqref{eq:EOMint} conjugated, in which the two baths enter through the intrinsic rate $\Gamma_{\rm int}$ and the intrinsic noise $N_{\rm int}$ of Eqs.~\eqref{eq:EOMint} and \eqref{eq:Nintmain}. 

We solve the equations by Fourier transform, $\tilde X(\omega)\equiv\int dt\,e^{i\omega t}\tilde X(t)$, such that $(\tilde X(\omega))^{\dagger} = \tilde X^{\dagger}(-\omega)$. We assume that the antimagnon mode coupled to the waveguide is stable, such that the transient of the initial state has decayed before the pulse. The drive enters through the spectrum of the pulse, $\Pi(\omega) = \int_0^{t_{\rm in}}dt\,e^{i\omega t}$, which has the width $1/t_{\rm in}$. The magnon amplitudes are
\begin{multline}
	\tilde m(k,\omega) = \chi_k(\omega)\left[ -ig(k)\tilde M^{\dagger}(\omega) - N_{\rm wg}(k,\omega) \right. \\
	\left. {}- i\mathcal{E}\,\Phi_s(k)\,\Pi(\omega-\Delta) \right],
	\label{eq:mkw-main}
\end{multline}
where
\begin{equation}
	\chi_k(\omega) = \frac{1}{\kappa_k/2 + i(\omega_k-\Omega-\omega)}
\end{equation}
is the susceptibility. Writing $\mathcal{I}_{\omega}[f(k)]\equiv\int dk\,f(k)\chi_k(\omega)$, the antimagnon amplitude is
\begin{multline}
	\tilde M^{\dagger}(\omega) = \chi_M(\omega)\left[ -N_{\rm int}^{\dagger}(\omega) - i\,\mathcal{I}_{\omega}\!\left[ g^{*}(k)\,N_{\rm wg}(k,\omega) \right] \right. \\
	\left. {}+ \mathcal{E}\,\Pi(\omega-\Delta)\,\mathcal{T}_{\rm sp}(\omega) \right],
	\label{eq:Mw-main}
\end{multline}
with the antimagnon susceptibility
\begin{equation}
	\chi_M(\omega) = \left[ \frac{\Gamma_{\rm int}}{2} - i\omega - \mathcal{T}_{\rm pp}(\omega) \right]^{-1}.
	\label{eq:chiM}
\end{equation}
The integrals over $k$ reduce to six responses $\mathcal{T}_{\mathrm{origin}\to\mathrm{destination}}$ between the three localized objects, the particle ${\rm p}$ at $x=0$, the source ${\rm s}$ at $-x_s$, and the detector ${\rm d}$ at $x_d$:
\begin{equation}
	\begin{aligned}
		\mathcal{T}_{\rm pp} &= \mathcal{I}_{\omega}\!\left[ \left| g(k) \right|^{2} \right], &\quad
		\mathcal{T}_{\rm dd} &= \mathcal{I}_{\omega}\!\left[ \left| \Phi_d \right|^{2} \right], \\
		\mathcal{T}_{\rm pd} &= \mathcal{I}_{\omega}\!\left[ g(k)\,\Phi_d^{*} \right], &
		\mathcal{T}_{\rm dp} &= \mathcal{I}_{\omega}\!\left[ g^{*}(k)\,\Phi_d \right], \\
		\mathcal{T}_{\rm sp} &= \mathcal{I}_{\omega}\!\left[ g^{*}(k)\,\Phi_s \right], &
		\mathcal{T}_{\rm sd} &= \mathcal{I}_{\omega}\!\left[ \Phi_d^{*}\,\Phi_s \right],
	\end{aligned}
	\label{eq:Tdef-main}
\end{equation}
where $\Phi_d(k)$ is the profile of the detector placed at $x_d$, introduced below Eq.~\eqref{eq:mobs}. These response functions are visualized in Fig.~\ref{fig:response}. The diagonal member $\mathcal{T}_{\rm pp}$ is the antimagnon self-energy due to the waveguide. In this notation, the output is
\begin{equation}
	\tilde m_d(\omega) = -i\mathcal{E}\,\Pi(\omega-\Delta)\,G(\omega) + \mathcal{N}(\omega),
	\label{eq:mobsout}
\end{equation}
with the response
\begin{equation}
	G(\omega) = \mathcal{T}_{\rm sd}(\omega) + \chi_M(\omega)\,\mathcal{T}_{\rm sp}(\omega)\,\mathcal{T}_{\rm pd}(\omega)
	\label{eq:gain}
\end{equation}
and the noise
\begin{equation}
	\mathcal{N}(\omega) = i\,\chi_M(\omega)\mathcal{T}_{\rm pd}(\omega)\,N_{\rm int}^{\dagger}(\omega) - \mathcal{I}_{\omega}\!\left[ G_k(\omega)\,N_{\rm wg}(k,\omega) \right],
	\label{eq:calN-main}
\end{equation}
where $G_k(\omega) = \Phi_d^{*}(k) + g^{*}(k)\chi_M(\omega)\mathcal{T}_{\rm pd}(\omega)$. The two terms of Eq.~\eqref{eq:gain} are the two paths from the source to the detector [see Fig.~\ref{fig:response}(a)]. The first term, $\mathcal{T}_{\rm sd}$, is direct transmission along the waveguide. This is the only term for the bare waveguide, giving $G^0 = \mathcal{T}_{\rm sd}$. The second term in $G(\omega)$ is absorption of the drive by the antimagnons followed by stimulated emission towards the detector, and it carries the antimagnon susceptibility $\chi_M$. For the noise, the first term of Eq.~\eqref{eq:calN-main} is the emission of the antimagnons driven by their intrinsic noise, carried to the detector by $\chi_M\mathcal{T}_{\rm pd}$. The second term is the thermal and vacuum noise of the waveguide, amplified in the same way as the signal. The noise preserves $[\tilde m_d(t),\tilde m_d^{\dagger}(t)] = 1$ [see App.~\ref{app:response:comm} for a derivation]. 

The noise is stationary, $\langle\mathcal{N}^{\dagger}(\omega')\mathcal{N}(\omega)\rangle = 2\pi\delta(\omega+\omega')s_N(\omega)$, with the noise spectral density
\begin{multline}
	s_N(\omega) = \Gamma_{\rm int}\left( n_{\rm int}+1+n_{\rm w}(\omega) \right) \left| \chi_M(\omega)\,\mathcal{T}_{\rm pd}(\omega) \right|^{2} \\
	{}+ 2n_{\rm w}(\omega)\,\mathrm{Re}\!\left[ \mathcal{T}_{\rm dd}(\omega) + \chi_M(\omega)\,\mathcal{T}_{\rm dp}(\omega)\,\mathcal{T}_{\rm pd}(\omega) \right],
	\label{eq:SN}
\end{multline}
where $n_{\rm w}(\omega) \equiv n_B(\Omega+\omega,T_{\rm w})$ is the thermal occupation of the waveguide on the resonance $\omega_k = \Omega+\omega$. Eqs.~\eqref{eq:gain} and \eqref{eq:SN} are the central results of this subsection, and App.~\ref{app:response:spectrum} gives the derivation of Eq.~\eqref{eq:SN}. We read Eq.~\eqref{eq:SN} term by term [see Fig.~\ref{fig:response}(b)]. The first term is radiation from the antimagnons, spontaneous and stimulated, propagated to the detector by $\chi_M\mathcal{T}_{\rm pd}$. It carries the intrinsic antimagnon occupation $n_{\rm int}$ and the thermal occupation $n_{\rm w}$ of the waveguide field that drives the antimagnons. The term in $\mathcal{T}_{\rm dd}$ is the thermal field of the waveguide arriving at the detector, independent of the particle. The last term is a round trip. Magnons travel from the detector's side towards the particle, $\mathcal{T}_{\rm dp}$, and are reflected back to the detector, $\chi_M\mathcal{T}_{\rm pd}$. This term is present when the particle radiates in both directions and the detector admits the roots with negative group velocity. 

Inserting Eq.~\eqref{eq:mobsout} into Eq.~\eqref{eq:mobsmeas}, we find that the signal in $m_{\rm obs}$ contains $G(\omega)$ averaged across the spectrum of the pulse, and the noise contains $s_N(\omega)$ averaged in the same way (App.~\ref{app:selective:measured}). We assume that the pulse is long compared with the response time of the particle, the times of flight through the source and the detector, and the propagation time from the source to the detector, such that both are flat across the width $1/t_{\rm in}$ of the spectrum of the pulse. The signal term of Eq.~\eqref{eq:structure} then contains $G(\Delta)$, and the noise in $m_{\rm obs}$ is
\begin{equation}
	S_N = \mathfrak{N}^{2}t_{\rm in}\,s_N(\Delta).
	\label{eq:Sm}
\end{equation}

\subsection{Response functions}
\label{sec:signal:response}

The four off-diagonal responses carry the phase $e^{iks}$ of the displacement $s$ between two objects, and we evaluate them by contour integration, with details in App.~\ref{app:response:functions}. The poles of $\chi_k(\omega)$ lie near the roots $k_j(\omega)$ of $\omega_k = \Omega+\omega$, with small imaginary parts proportional to the damping. We obtain
\begin{equation}
	\begin{aligned}
		\mathcal{T}_{\rm sd} &\approx \sum_{v_j>0}\phi_{d,j}^{*}\,\phi_{s,j}\,\Lambda_j\!\left( x_s+x_d,\omega \right), \\
		\mathcal{T}_{\rm pd} &\approx \sum_{v_j>0}g_j\,\phi_{d,j}^{*}\,\Lambda_j\!\left( x_d,\omega \right), \\
		\mathcal{T}_{\rm sp} &\approx \sum_{v_j>0}g_j^{*}\,\phi_{s,j}\,\Lambda_j\!\left( x_s,\omega \right), \\
		\mathcal{T}_{\rm dp} &\approx \sum_{v_j<0}g_j^{*}\,\phi_{d,j}\,\Lambda_j\!\left( -x_d,\omega \right),
	\end{aligned}
	\label{eq:Toffdiag-main}
\end{equation}
where $g_j\equiv g(k_j(\omega))$, $\phi_{X,j}\equiv\phi_X(k_j(\omega))$ with $X\in\{s,d\}$, $\kappa_j = \kappa_{k_j(\omega)}$, and $v_j(\omega)$ is the group velocity at $k_j(\omega)$. Each pole contributes a propagation factor
\begin{equation}
	\Lambda_j(s,\omega) = \frac{2\pi}{\left| v_j \right|}\,e^{ik_js}\,e^{-\left| s \right|/\lambda_j},
	\label{eq:Lambda}
\end{equation}
where $\lambda_j = 2|v_j|/\kappa_j$ is the decay length. The factor $\Lambda_j$ is a phase and an attenuation over the time of flight. The contour argument requires that the particle does not overlap the source or the detector, $x_X > w_X+L$, with $L$ the extent of the particle. It discards a small transient at short separations, and the radiative photons inside the magnet, which couple weakly to the source and the detector. Note that $\mathcal{T}_{\rm pd}$ collects the forward-moving roots and $\mathcal{T}_{\rm dp}$ the backward-moving ones. Thus, the device is not directional in general. 

The contour integral does not apply to the self-energy $\mathcal{T}_{\rm pp}$. We assume that the particle is short compared with the decay length $\lambda_j$ of Eq.~\eqref{eq:Lambda}, $L\ll\lambda_j$, and that $\Omega+\omega$ lies farther than $\kappa_j$ from the band edges of the waveguide, where $v_j$ vanishes. The real part of $\mathcal{T}_{\rm pp}$ is then evaluated on the resonance $\omega_k=\Omega+\omega$ (App.~\ref{app:response:functions}), and we get
\begin{equation}
	\mathrm{Re}\!\left[ \mathcal{T}_{\rm pp}(\omega) \right] \approx \pi\sum_j\frac{\left| g_j \right|^{2}}{\left| v_j \right|} = \frac{\gamma_{\rm w}(\omega)}{2},
	\label{eq:gammaw}
\end{equation}
where $\gamma_{\rm w}(\omega)$ is the rate at which the particle radiates pairs at all resonant wavevectors. The frequency dependence comes from the dependence of $k_j$ on $\omega$. It is negligible for $\gamma_{\rm w}L\ll|v_j|$ and for $\Omega$ farther than $\gamma_{\rm w}$ from the band edges (App.~\ref{app:response:functions}), and we approximate $\gamma_{\rm w}(\omega) \approx \gamma_{\rm w}(0)$. The imaginary part of $\mathcal{T}_{\rm pp}$ shifts the antimagnon frequency, and we absorb it into $\Omega$, which is thus the antimagnon frequency renormalized by the waveguide. The antimagnon susceptibility is then a Lorentzian, $\chi_M(\omega) = (\Gamma/2-i\omega)^{-1}$, with the net linewidth
\begin{equation}
	\Gamma = \Gamma_{\rm int} - \gamma_{\rm w} = \gamma_{\rm e} - \gamma_{\rm p} - \gamma_{\rm w}.
	\label{eq:Gamma}
\end{equation}

The noise requires the real part of the detector's own response $\mathcal{T}_{\rm dd}$. For a detector short compared with the decay length, $w_d\ll\lambda_j$, evaluating it on the resonance gives 
\begin{equation}
	2\mathrm{Re}[\mathcal{T}_{\rm dd}(\omega)] \approx 2\pi\sum_j \frac{|\phi_{d,j}|^{2}}{|v_j|}.
	\label{eq:Tdd-main}
\end{equation}

\subsection{Wavevector selection}
\label{sec:signal:branch}

The resonance $\omega_k = \Omega+\Delta$ is in general degenerate. A source and a detector of finite width in $k$ can be made to select a root with a given wavevector. We consider profiles uniform across their support, $\phi_X(x) = e^{ik_0x}/\sqrt{2w_X}$ for $|x|<w_X$, and selective about a wavevector $k_0$ with $\omega_{k_0}=\Omega+\Delta$. Their transforms are
\begin{equation}
	\phi_X(k) = \sqrt{\frac{w_X}{\pi}}\ \mathrm{sinc}\!\left( w_X(k-k_0) \right),
	\label{eq:profile}
\end{equation}
where $X\in\{s,d\}$, $\mathrm{sinc}\,u \equiv \sin u/u$, and we assume $1/w_X \ll |k_0-k_j|$ for all other roots. The sums in Eq.~\eqref{eq:Toffdiag-main} then reduce to one term each, and $\mathcal{T}_{\rm dp}=0$. Linearizing $\omega_{k_j}=\Omega+\omega$ about $k_0$ gives $k_j(\omega) \approx k_0+(\omega-\Delta)/v_0$, where $v_0>0$ is the group velocity at $k_0$, and the profiles enter the frequency integrals as
\begin{equation}
	\phi_{X,0} = \sqrt{\frac{w_X}{\pi}}\ \mathrm{sinc}\!\left( \tau_X(\omega-\Delta) \right),
	\label{eq:tof}
\end{equation}
where $\tau_X = w_X/v_0$ is half the time of flight through the source or the detector.

At the drive, the root is $k_0$, $\mathrm{sinc}\,0=1$, and we write $g_0\equiv g(k_0)$ and $\lambda_0$ for the decay length at $k_0$. The response is $G(\Delta) = G^0(\Delta) \mathcal{G}(\Delta)$, where the bare response is
\begin{equation}
	G^0(\Delta) = \frac{2\sqrt{w_sw_d}}{v_0}\,e^{ik_0(x_s+x_d)}\,e^{-(x_s+x_d)/\lambda_0},
	\label{eq:Gselected}
\end{equation}
and the gain is
\begin{equation}
	\mathcal{G}(\Delta) = 1 + \frac{\gamma_{{\rm w}0}}{\Gamma/2-i\Delta},
	\label{eq:calG}
\end{equation}
with $\gamma_{{\rm w}0} = 2\pi|g_0|^{2}/v_0$ being the part of the pair-radiation rate $\gamma_{\rm w}$ carried by the selected wavevector. The widths of the source and the detector cancel from the ratio. Thus, the transport loss is in the prefactor, and the antimagnon gain is in $\mathcal{G}$.

Eq.~\eqref{eq:calG} is a Lorentzian response of half-width $\Gamma/2$. The gain--bandwidth product is
\begin{equation}
	\left( \mathcal{G}(0)-1 \right)\Gamma = 2\gamma_{{\rm w}0}.
	\label{eq:gbw}
\end{equation}
If $\mu_s$ is chosen such that $\Gamma\to0$, the gain rises and the line narrows at a fixed product, which increases with the coupling of the particle to the collected wavevector. The gain is flat across the spectrum of the pulse for $t_{\rm in}\gg1/\Gamma$, which is the condition on the response time of the particle in Eq.~\eqref{eq:Sm}.

With the single root at $k_0$ and for $t_{\rm in}\gg\tau_d$, the noise in the measured mode is $S_N = n_{\rm w}+\mathcal{S}_N$ (App.~\ref{app:selective:measured}), where $n_{\rm w}\equiv n_{\rm w}(\Delta)$ is the thermal occupation of the waveguide at the drive frequency, and the added noise is
\begin{equation}
	\mathcal{S}_N = \frac{\gamma_{{\rm w}0}\Gamma_{\rm int}\left( n_{\rm int}+1+n_{\rm w} \right)}{\Gamma^{2}/4+\Delta^{2}}\,e^{-2x_d/\lambda_0}.
	\label{eq:calSN}
\end{equation}
$\mathcal{S}_N$ is a Lorentzian in $\Delta$ with the half-width $\Gamma/2$ of the gain. The width of the detector cancels. For the bare waveguide, $\gamma_{{\rm w}0}=0$, and Eq.~\eqref{eq:calSN} vanishes, such that $S_N^0 = n_{\rm w}$. Thus, $\mathcal{S}_N$ is the noise added by the amplifier, as defined in Eq.~\eqref{eq:gaindef}. This added noise degrades the quality of the amplification, and in the next section, we study its effect on the sensitivity of magnon detection.

\section{Sensitivity gain}
\label{sec:snr}

In this section, we evaluate the gain in sensitivity that the particle provides, through two figures of merit, the improvement of the signal-to-noise ratio (SNR) and the number of input magnons needed for unity SNR. We use the results of Sec.~\ref{sec:signal}, for illustrative parameters, with both the waveguide and the particle made of YIG and the spin-transfer torque provided by a Pt contact.

We assume that the detector adds $S_{\rm det}$ magnons to its reading, independent of the field it reads, as for BLS~\cite{Mine2024}. The pulse excites $N_{\rm in} = 2\tau_s|\mathcal{E}|^{2}t_{\rm in}$ magnons at $k_0$ (App.~\ref{app:selective:measured}). The SNR at the detector is then (App.~\ref{app:snr:improve})
\begin{equation}
	\mathcal{R} = \frac{\left| \mathcal{G}(\Delta) \right|^{2}N_{\rm in}\,e^{-2(x_s+x_d)/\lambda_0}}{n_{\rm w}+\mathcal{S}_N+S_{\rm det}}.
	\label{eq:SNR}
\end{equation}
For the bare waveguide read by the same detector, the SNR $\mathcal{R}^0$ is given by the same formula with $\mathcal{G}\to1$ and $\mathcal{S}_N\to0$. The number $N^{*}$ of input magnons needed for unity SNR is the value of $N_{\rm in}$ at which $\mathcal{R}=1$, and $N^{*}_0$ is its value for the bare waveguide. Their ratio is $N^{*}_0/N^{*} = \mathcal{R}/\mathcal{R}^0$, which does not depend on $N_{\rm in}$. $N^{*}$ refers to a single measurement. Averaging over repeated measurements lowers $N^{*}$ and $N^{*}_0$ by the same factor, and leaves their ratio unchanged.

\subsection{Numbers}
\label{sec:snr:numbers}

\begin{table}[tb]
	\caption{Parameters of Figs.~\ref{fig:sdet}--\ref{fig:nstar0}.}
	\label{tab:numbers}
	\begin{ruledtabular}
		\begin{tabular}{lll}
			Quantity & Symbol & Value \\
			\hline
			Antimagnon frequency & $\Omega/2\pi$ & $5$~GHz \\
			Gilbert rate & $\gamma_{\rm p}/2\pi$ & $5$~MHz \\
			Spin-pumping linewidth coefficient & $\alpha_{\rm sp}$ & $10^{-2}$ \\
			Collected radiative rate & $\gamma_{{\rm w}0}/2\pi$ & $20$~MHz \\
			Total radiative rate & $\gamma_{\rm w}$ & $2\gamma_{{\rm w}0}$ \\
			Number of spins in the particle & $2S$ & $1.9\times10^{6}$ \\
		\end{tabular}
	\end{ruledtabular}
\end{table}

In this subsection, we collect the parameters of Secs.~\ref{sec:snr:improve} and \ref{sec:snr:nstar} in Table~\ref{tab:numbers}. We take a YIG particle on Pt at $\Omega/2\pi=5$~GHz, with the Gilbert rate $\gamma_{\rm p}/2\pi=5$~MHz. We take $\alpha_{\rm sp}=10^{-2}$, i.e., an increase of the Gilbert damping parameter by $\alpha_{\rm sp}/2=5\times10^{-3}$, such that the electron channel dominates the intrinsic rate, $\gamma_{\rm e}\gg\gamma_{\rm p}$ for $\mu_s-\Omega\sim\Omega$. Spin pumping into Pt has been measured to raise the damping of YIG films and microdisks by several times their Gilbert damping~\cite{Sun2013}. 

We take the collected radiative rate $\gamma_{{\rm w}0}/2\pi=20$~MHz. This order-of-magnitude estimate is scaled down from the broadening of the resonance of Co nanowires on a YIG film, caused by the emission of spin waves~\cite{Wang2021}.

We consider two regimes of temperature. In the first, all three baths are at room temperature, $T_{\rm e}=T_{\rm p}=T_{\rm w}=300$~K. At this temperature, the waveguide contributes $n_{\rm w}\approx1.2\times10^{3}$ magnons per mode. We neglect Joule heating of the metal that carries the current. We find that raising $T_{\rm e}$ to $400$~K, with $T_{\rm p}$ and $T_{\rm w}$ at $300$~K, changes the figures of merit of Secs.~\ref{sec:snr:improve} and \ref{sec:snr:nstar} by less than $20\%$ at a fixed $\Gamma$. It lowers the largest gain, at the linearization floor below, by about $30\%$. In the second regime, the three baths are at zero temperature. We take $k_BT_{\rm p}\ll\hbar\Omega$, $k_BT_{\rm w}\ll\hbar(\Omega+\Delta)$, and $k_BT_{\rm e}\ll\hbar(\mu_s-\Omega)$, such that $n_{\rm p}$, $n_{\rm w}$, and $n_{\rm e}$ vanish. For $\Omega/2\pi=5$~GHz, this requires temperatures well below $200$~mK in each bath, including the metal that carries the current. In both regimes, we vary the detector noise $S_{\rm det}$ between $10^{3}$ and $10^{9}$.

We assume reciprocal coupling, in which the particle couples equally to the two resonant roots $\pm k_0$ of a reciprocal waveguide, such that $\gamma_{\rm w}=2\gamma_{{\rm w}0}$. The detector collects the forward root. With the waveguide damping $\kappa_0=10^{-4}\,\Omega$ and the group velocity $v_0=1$~km/s, the decay length is $\lambda_0=2v_0/\kappa_0\approx0.6$~mm. We place the source and the detector a few microns from the particle, such that $x_s,x_d\ll\lambda_0$, and the damping of the waveguide does not enter. The widths of the source and the detector and the duration of the pulse do not enter the figures of merit, provided that the pulse satisfies the conditions above Eq.~\eqref{eq:Sm} and keeps the coherent antimagnon number small, as assumed below Eq.~\eqref{eq:NAMmain}.

The linearized theory of Sec.~\ref{sec:open} requires the number of antimagnons to be small compared with the number $2S$ of spins in the particle. We take $2S=1.9\times10^{6}$, i.e., $M_sV/\mu_B$ for a YIG cube of volume $V=50{\times}50{\times}50$~nm$^{3}$ and saturation magnetization $M_s=140$~kA/m. During the pulse, the antimagnon number is $N_{\rm AM}^{\rm th}+N_{\rm AM}^{\rm coh}$, with the thermal and the coherent parts (App.~\ref{app:snr:number})
\begin{equation}
	\begin{aligned}
		N_{\rm AM}^{\rm th} &= \frac{\Gamma_{\rm int}n_{\rm int}+\gamma_{\rm w}\left( n_{\rm w}(0)+1 \right)}{\Gamma}, \\
		N_{\rm AM}^{\rm coh} &= \left| \mathcal{G}(\Delta)-1 \right|^{2}\frac{N_{\rm in}}{\gamma_{{\rm w}0}t_{\rm in}}.
	\end{aligned}
	\label{eq:NAMmain}
\end{equation}
The thermal part diverges at the threshold, and we stop the curves where it reaches $0.1\times2S$. At this number, the Holstein--Primakoff square root is about $0.95$. The coherent part depends on the pulse through $N_{\rm in}/t_{\rm in}$. We assume a pulse long enough for $N_{\rm AM}^{\rm coh}\ll0.1\times2S$, such that the floor is set by the thermal part. We neglect the nonlinear frequency shift of the antimagnons, assuming that the cube has no shape anisotropy and that the magnetocrystalline anisotropy of YIG is weak.
The threshold, $\Gamma=0$, is at $\mu_s=1.90\,\Omega$. At $300$~K, the linearization floor is at $\Gamma=0.031\gamma_{{\rm w}0}$, i.e., $\mu_s=1.91\,\Omega$ and $|\mathcal{G}(0)|^{2}=4.2\times10^{3}$. At zero temperature, $N_{\rm AM}^{\rm th}=(\gamma_{\rm p}+\gamma_{\rm w})/\Gamma$ (App.~\ref{app:snr:number}), and the linearization breaks down for $\Gamma<1.2\times10^{-5}\gamma_{{\rm w}0}$.

\subsection{SNR improvement}
\label{sec:snr:improve}

\begin{figure}[t]
	\includegraphics[width=\columnwidth]{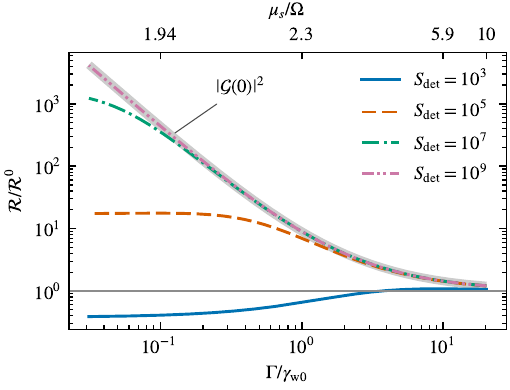}
	\caption{Improvement of the SNR, Eq.~\eqref{eq:Rratiodet}, on resonance against the net linewidth $\Gamma$, for four detector noises $S_{\rm det}$. The gray band is the gain $|\mathcal{G}(0)|^{2}$, the limit of $\mathcal{R}/\mathcal{R}^0$ for $S_{\rm det}\to\infty$. The curves run from the linearization floor of Sec.~\ref{sec:snr:numbers} to $\mu_s=10\,\Omega$, given on the top axis. The gray line marks $\mathcal{R}/\mathcal{R}^0=1$. The three baths are at $300$~K, and the other parameters are listed in Table~\ref{tab:numbers}.}
	\label{fig:sdet}
\end{figure}

In this subsection, we find the improvement $\mathcal{R}/\mathcal{R}^0$ of the SNR at room temperature, as the spin accumulation is lowered towards the threshold $\Gamma=0$. Dividing Eq.~\eqref{eq:SNR} by its value for the bare waveguide, we find
\begin{equation}
	\frac{\mathcal{R}}{\mathcal{R}^0} = \frac{\left| \mathcal{G}(\Delta) \right|^{2}\left( n_{\rm w}+S_{\rm det} \right)}{n_{\rm w}+\mathcal{S}_N+S_{\rm det}}.
	\label{eq:Rratio}
\end{equation}
The number of input magnons and the attenuation of the signal cancel. The added noise keeps the attenuation $e^{-2x_d/\lambda_0}$ from the particle to the detector [see Eq.~\eqref{eq:calSN}]. The particle is useful when it improves the SNR, $\mathcal{R}>\mathcal{R}^0$, i.e.,
\begin{equation}
	\mathcal{S}_N < \left( \left| \mathcal{G}(\Delta) \right|^{2}-1 \right)\left( n_{\rm w}+S_{\rm det} \right).
	\label{eq:improve}
\end{equation}

For a detector within a decay length, $x_d\ll\lambda_0$, inserting Eqs.~\eqref{eq:calG} and \eqref{eq:calSN} into Eq.~\eqref{eq:Rratio} gives (App.~\ref{app:snr:improve})
\begin{multline}
	\frac{\mathcal{R}}{\mathcal{R}^0}-1 = \\
	\frac{\gamma_{{\rm w}0}[ \Gamma_{\rm int}( S_{\rm det}-n_{\rm int}-1 )-( \gamma_{\rm w}-\gamma_{{\rm w}0} )( n_{\rm w}+S_{\rm det} ) ]}{( \Gamma^{2}/4+\Delta^{2} )( n_{\rm w}+S_{\rm det} )+\gamma_{{\rm w}0}\Gamma_{\rm int}( n_{\rm int}+1+n_{\rm w} )}.
	\label{eq:Rratiodet}
\end{multline}
Neglecting the dependence of $n_{\rm w}$ on $\Delta$, $\mathcal{R}/\mathcal{R}^0-1$ is a Lorentzian in $\Delta$ (App.~\ref{app:snr:improve}). It is wider than the gain, which has the half-width $\Gamma/2$, since the added noise, which limits the improvement close to resonance, decreases with $|\Delta|$ together with the gain.

The denominator of Eq.~\eqref{eq:Rratiodet} is positive, and the particle improves the SNR when the numerator is positive, independently of the detuning. Since $\gamma_{\rm w}\ge\gamma_{{\rm w}0}$, this requires $S_{\rm det}>n_{\rm int}+1$. Thus, an improvement requires the particle noise to be less than the detector noise. At room temperature, $n_{\rm int}\gg1$, and the condition becomes (App.~\ref{app:snr:improve})
\begin{equation}
	\Gamma > \gamma_{{\rm w}0}\left( \frac{S_c}{S_{\rm det}}-1 \right),
	\label{eq:useclassical}
\end{equation}
where $\gamma_{{\rm w}0} S_c = \Gamma_{\rm int}n_{\rm int}+(\gamma_{\rm w}-\gamma_{{\rm w}0})n_{\rm w}$ is the noise rate that the particle receives from its two baths and from the waveguide modes that the detector does not collect. $S_c$ does not depend on $\mu_s$ in the classical regime because $\Gamma_{\rm int}n_{\rm int}$ does not [see Eq.~\eqref{eq:nintclassical}]. For high detector noise $S_{\rm det}>S_c$, this bound on $\Gamma$ is negative, and the particle improves the SNR at every $\mu_s$ above the threshold. For $S_{\rm det}<S_c$, the particle lowers the SNR close to the threshold, where the gain diverges. Thus, a larger gain does not always give a better SNR.

We evaluate Eq.~\eqref{eq:Rratiodet} at $300$~K, with the parameters of Sec.~\ref{sec:snr:numbers}. We find $S_c=4.7\times10^{3}$. In Fig.~\ref{fig:sdet}, the improvement tends to one at large $\Gamma$ for the four detector noises. For $\Gamma\gg\gamma_{{\rm w}0}$, the contribution of the particle to the gain, $\mathcal{G}(0)-1=2\gamma_{{\rm w}0}/\Gamma$, vanishes, and the particle gives no improvement. For small detector noise, $S_{\rm det} = 10^3$ in the figure, the amplification is not needed, and the added noise lowers the SNR below that of the bare waveguide for $\Gamma<3.7\gamma_{{\rm w}0}$, as given by Eq.~\eqref{eq:useclassical}. For high detector noise, the bare waveguide has a low SNR, and the amplification helps as $\Gamma$ is lowered towards the threshold. By Eq.~\eqref{eq:Rratio}, the improvement lies below the gain, and it approaches the gain for $\mathcal{S}_N\ll n_{\rm w}+S_{\rm det}$. The added noise grows with the gain as $|\mathcal{G}(0)-1|^{2}$ [see Eqs.~\eqref{eq:calG} and \eqref{eq:calSN}]. The improvement saturates once the added noise $\mathcal{S}_N$ is much higher than the bare noise $n_{\rm w}+S_{\rm det}$ and the gain is large, $\Gamma\ll\gamma_{{\rm w}0}$, because the signal and the noise at the detector then grow together with the gain. For $S_{\rm det}>S_c$, the first condition implies the second.

\subsection{Magnon numbers}
\label{sec:snr:nstar}

\begin{figure}[t]
	\includegraphics[width=\columnwidth]{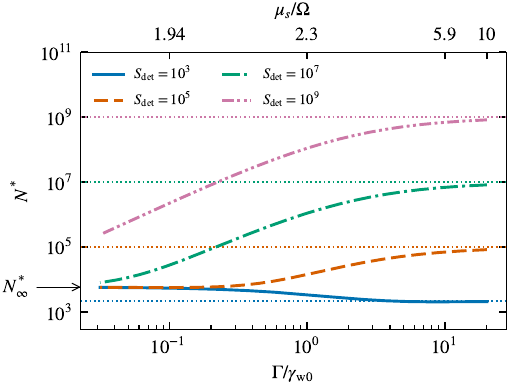}
	\caption{Number of input magnons $N^{*}$ needed for unity SNR, Eq.~\eqref{eq:Nstar}, with the axes, range, baths, detector noises, and parameters of Fig.~\ref{fig:sdet}. The dotted lines mark the bare values $N^{*}_0=n_{\rm w}+S_{\rm det}$, in the color of each curve, and the arrow on the vertical axis marks the limit $N^{*}_{\infty}$ of Eq.~\eqref{eq:Ninf}.}
	\label{fig:nstar300}
\end{figure}

In this subsection, we find the number $N^{*}$ of input magnons needed for unity SNR, and evaluate it at room temperature and at zero temperature. We work on resonance, $\Delta=0$, with the source and the detector within a decay length, as in Sec.~\ref{sec:snr:numbers}.

Setting $\mathcal{R}=1$ in Eq.~\eqref{eq:SNR}, and inserting Eqs.~\eqref{eq:calG} and \eqref{eq:calSN} at $\Delta=0$, we find (App.~\ref{app:snr:nstar})
\begin{equation}
	N^{*} = \frac{4\gamma_{{\rm w}0}\Gamma_{\rm int}\left( n_{\rm int}+1+n_{\rm w} \right) + \Gamma^{2}\left( n_{\rm w}+S_{\rm det} \right)}{\left( \Gamma+2\gamma_{{\rm w}0} \right)^{2}}.
	\label{eq:Nstar}
\end{equation}
The bare waveguide needs $N^{*}_0 = n_{\rm w}+S_{\rm det}$, which is also the limit of $N^*$ for $\mu_s \rightarrow \infty$, where $\Gamma\rightarrow \infty$.

Since $\Gamma_{\rm int}\ge\Gamma+\gamma_{{\rm w}0}$ by Eq.~\eqref{eq:Gamma} and $n_{\rm int}+1+n_{\rm w}\ge1$, the numerator of Eq.~\eqref{eq:Nstar} exceeds its denominator by at least $\Gamma^{2}(S_{\rm det}-1)$. Thus, $N^{*} > 1$ for $S_{\rm det}>1$, regardless of the other parameters. If $\mu_s$ is chosen such that $\Gamma\to0$, Eq.~\eqref{eq:Nstar} becomes
\begin{equation}
	N^* \rightarrow N^{*}_{\infty} = \frac{\gamma_{\rm w}}{\gamma_{{\rm w}0}}\left( n_{\rm int}+1+n_{\rm w} \right),
	\label{eq:Ninf}
\end{equation}
with $n_{\rm int}$ at the threshold value of $\mu_s$. It does not depend on $S_{\rm det}$. Thus, close to the threshold, the required input is set by the occupations of the baths and by the fraction of the radiation that the detector collects. The particle lowers the required input below $N^{*}_0$ close to the threshold for $S_{\rm det}>N^{*}_{\infty}-n_{\rm w}$. At $300$~K, Eq.~\eqref{eq:Ninf} gives $N^{*}_{\infty} = 2(n_{\rm int}+1+n_{\rm w}) = 5.9\times10^{3}$, with $n_{\rm int} = 1.7\times10^{3}$ at the threshold. 

In Fig.~\ref{fig:nstar300}, $N^{*}$ falls towards $N^{*}_{\infty}$ as $\Gamma$ is lowered towards the threshold for $S_{\rm det}\ge10^{5}$, and it rises towards $N^{*}_{\infty}$ for $S_{\rm det}=10^{3}$. The minima below $N^{*}_{\infty}$ are shallower than $5\%$. For $\Gamma\gg\gamma_{{\rm w}0}$, each curve approaches its bare value $N^{*}_0$, the dotted line of the same color. As $\Gamma$ is lowered, the curves approach each other and tend to $N^{*}_{\infty}$, which does not depend on $S_{\rm det}$ [see Eq.~\eqref{eq:Ninf}].

The curves for $S_{\rm det}=10^{7}$ and $10^{9}$ end above $N^{*}_{\infty}$. At the linearization floor, the gain $|\mathcal{G}(0)|^{2}=4.2\times10^{3}$ raises the added noise to $\mathcal{S}_N=2.4\times10^{7}$, which is comparable to $S_{\rm det}=10^{7}$ and far below $S_{\rm det}=10^{9}$. For $S_{\rm det}=10^{9}$, $N^{*}\simeq S_{\rm det}/|\mathcal{G}(0)|^{2}$, and the reduction $N^{*}_0/N^{*}$ is the gain, as on the gray band of Fig.~\ref{fig:sdet}. Thus, for these detectors, the smallest input is limited by the number $2S$ of spins in the particle, which sets the linearization floor.

\begin{figure}[t]
	\includegraphics[width=\columnwidth]{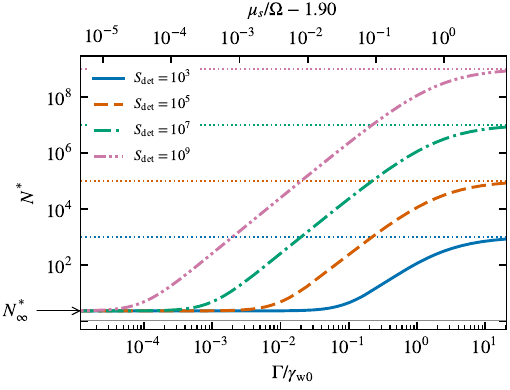}
	\caption{As Fig.~\ref{fig:nstar300}, with the three baths at zero temperature. The top axis gives the distance $\mu_s/\Omega-1.90$ from the threshold of Sec.~\ref{sec:snr:numbers}. The dotted lines mark the bare values $N^{*}_0=S_{\rm det}$, and the gray line marks $N^{*}=1$.}
	\label{fig:nstar0}
\end{figure}

In Fig.~\ref{fig:nstar0}, we plot $N^{*}$ as the spin accumulation $\mu_s$ is decreased, with all baths at zero temperature. Owing to Joule heating, this case is experimentally challenging to achieve. Nevertheless, it illustrates the fundamental limits of this amplification. $N^{*}$ decreases as $\Gamma$ is lowered towards the threshold, and the four curves meet on a plateau at $N^{*}_{\infty}$. For $\Gamma\gg\gamma_{{\rm w}0}$, each curve approaches its bare value $N^{*}_0=S_{\rm det}$, since the bare waveguide adds no noise at zero temperature. Every curve lies below its bare value, since $S_{\rm det}$ exceeds $N^{*}_{\infty}$ for the four detector noises.

At zero temperature, $n_{\rm p}$ and $n_{\rm e}$ vanish, and $\Gamma_{\rm int}(n_{\rm int}+1)=\gamma_{\rm e}$ [see Eq.~\eqref{eq:nint}]. Since $\Gamma_{\rm int}=\gamma_{\rm w}$ at the threshold, Eq.~\eqref{eq:Ninf} becomes $N^{*}_{\infty}=\gamma_{\rm e}/\gamma_{{\rm w}0}$, the ratio of the rate of electronic noise to that of the waveguide input. At the threshold, the electron bath balances the gain from the radiation of pairs and from Gilbert damping, $\gamma_{\rm e}=\gamma_{\rm w}+\gamma_{\rm p}$ by Eq.~\eqref{eq:Gamma}, such that 
\begin{equation}
	\text{0K}:\ N^{*}_{\infty} = \frac{\gamma_{\rm w}+\gamma_{\rm p}}{\gamma_{{\rm w}0}},
\end{equation}
i.e., $2.25$ for the parameters of Table~\ref{tab:numbers}. For reciprocal coupling, $N^{*}_{\infty}=2+\gamma_{\rm p}/\gamma_{{\rm w}0}$, which is at least two magnons even for infinitesimal Gilbert damping. 

A larger $S_{\rm det}$ requires a smaller $\Gamma$ for $N^*$ to saturate. The edge lies where the two terms in the numerator of Eq.~\eqref{eq:Nstar} are comparable, at $\Gamma\simeq2\gamma_{{\rm w}0}(N^{*}_{\infty}/S_{\rm det})^{1/2}$, i.e., from $9.5\times10^{-2}\gamma_{{\rm w}0}$ for $S_{\rm det}=10^{3}$ to $9.5\times10^{-5}\gamma_{{\rm w}0}$ for $S_{\rm det}=10^{9}$.

\section{Discussion}
\label{sec:discussion}

We have studied the amplification of propagating magnons by antimagnons in a nanomagnet held in the inverted state by a spin current. We computed the noise that the amplifier adds at the detector together with its gain, and compared the signal-to-noise ratio (SNR) with that of the bare waveguide read by the same detector. We find that, in the linear theory, the gain diverges as the spin accumulation is lowered towards the stability threshold of the inverted state. The gain--bandwidth product stays fixed, and it is given by the rate of antimagnon decay into the waveguide. The noise that the antimagnons radiate into the waveguide grows together with the gain. Thus, the amplifier does not improve the SNR of a noiseless detector; rather, it improves the SNR when the technical noise of the detector exceeds the noise of the antimagnons. For the parameters of Sec.~\ref{sec:snr:numbers} at room temperature, the particle improves the SNR at all spin accumulations above the threshold when the detector adds more than about $5000$ magnons to its reading.

We have assumed circularly polarized antimagnons, which holds for isotropic particles. For elliptical precession, the spin current also generates antimagnons, which raises the threshold and the noise of the antimagnons. We have also taken the current that generates the spin current to be constant. Slow fluctuations of this current make the spin accumulation fluctuate, and the spin accumulation must stay above the threshold by more than its fluctuations. We expect this to hold at room temperature, where the linearization floor of Sec.~\ref{sec:snr:numbers} keeps the plots away from the threshold. At zero temperature, the fluctuations may limit how closely the threshold can be approached. 

We have considered pulses that are long compared with the response time of the antimagnons for convenience. A shorter pulse is amplified as well, and we expect to achieve nearly the same gain. However, its output may be broader in time than the input because the signal is stored in the antimagnons, and radiated over their lifetime. 


Our numbers do not include the heating of the particle by the current, although the theory accounts for it through the temperatures of the electrons and of the particle. Compared with the room-temperature results, raising the electron temperature to $\SI{400}{\kelvin}$ changes the SNR improvement by less than $20\%$ (Sec.~\ref{sec:snr:numbers}). The zero-temperature limit, on the other hand, is reachable only if the Joule heating is efficiently removed from the metal. This experimental challenge is eased by the small size of the nanomagnet.

As the gain of each nanomagnet is limited by its nonlinearities, further gain can be achieved by cascading multiple inverted nanomagnets. In this case, there could be interference effects that shift the instability threshold of each nanomagnet. This analysis is left for future work.

\begin{acknowledgments}
S.S. acknowledges the support of a fellowship from ``la Caixa'' Foundation (ID 100010434) with the fellowship code LCF/BQ/PI25/12100023, and grant ``Excelencia María de Maeztu'' CEX2023-001316-M funded by MICIU/AEI/10.13039/501100011033. A.L.B. and R.A.D. acknowledge support from ``Black holes on a chip'' with project number OCENW.KLEIN.502 and ``Fluid Spintronics'' with project number VI.C.182.069. Both are financed by the Dutch Research Council (NWO). 
\end{acknowledgments}

\appendix

\section{Antimagnon equations of motion}
\label{app:eom}

In this appendix, we derive the Langevin terms $\mathcal{L}_b$ of Eq.~\eqref{eq:EOMexact} and their Markovian form, Eq.~\eqref{eq:Lmarkov}, used in Sec.~\ref{sec:open:general}. We treat the two baths together, $b \in \{{\rm p},{\rm e}\}$, since the general case costs little more than a single bath. The waveguide is kept explicit and is treated in App.~\ref{app:response}.

The antimagnon mode has $H_{\rm AM}^{0} = -\hbar \Omega M^{\dagger} M$, with $[M,M^{\dagger}]=1$ and $\Omega>0$. The total Hamiltonian is
\begin{equation}
	H(t) = H_{\rm AM}^{0} + \sum_b\left( H_b + V_b \right) + H_{\rm wg}(t) + H_{\rm c},
	\label{eq:Htot-app}
\end{equation}
where $H_b$ is the Hamiltonian of bath $b$, $V_b$ its coupling to the mode, and $H_{\rm wg}(t)$ the Hamiltonian of the waveguide, which includes the dissipation of the waveguide and a pulsed source, through which it depends on time. The magnons $m(k)$ of the waveguide, of wavevector $k$, satisfy $[m(k),m^{\dagger}(k')]=\delta(k-k')$, and $H_{\rm c} = \hbar\int dk\,\left[ g(k)\,m^{\dagger}(k)M^{\dagger} + \text{h.c.} \right]$ couples them to the mode, with the amplitude $g(k)$. Each bath couples to the mode through $V_b = \hbar\left( M^{\dagger} O_b + M O_b^{\dagger} \right)$, where $O_b$ is an operator of bath $b$, and $\sum_b V_b$ is the total bath coupling. The Hamiltonian of bath $b$ is
\begin{equation}
	H_b = \hbar \int d\omega\,\omega\,P_b(\omega),
\end{equation}
where $P_b(\omega)$ projects onto the eigenstates of bath $b$ with frequency $\omega$, and $\int d\omega\,P_b(\omega)=1$. Operators of different baths commute.

We work in the frame generated by
\begin{equation}
	H_{\rm rot} = H_{\rm AM}^{0} + \hbar\Omega\int dk\,m^{\dagger}(k)m(k) + H_{\rm p} + H_{\rm e},
	\label{eq:H0-app}
\end{equation}
with the two evolutions
\begin{equation}
	\begin{aligned}
		\overline{X}(t) &= \mathcal{U}_0^{\dagger}(t)\,X\,\mathcal{U}_0(t), \\
		\tilde{X}(t) &= \mathcal{U}_{\rm rot}^{\dagger}(t)\,X\,\mathcal{U}_{\rm rot}(t),
	\end{aligned}
	\label{eq:tildedef-app}
\end{equation}
where $\mathcal{U}_{\rm rot}(t) = \mathcal{U}_0^{\dagger}(t)\,\mathcal{U}(t)$, $\mathcal{U}_0(t) = e^{-iH_{\rm rot}t/\hbar}$, and $\mathcal{U}(t)$ is the evolution operator of $H(t)$, which satisfies $i\hbar\,\dot{\mathcal{U}}(t) = H(t)\,\mathcal{U}(t)$, with $\mathcal{U}(t_0)=\mathcal{U}_0(t_0)$ at a preparation time $t_0$ long before the pulse, such that $\mathcal{U}_{\rm rot}(t_0)=1$. A bar denotes evolution under $H_{\rm rot}$ alone, applied to a Schr\"odinger operator, and a tilde the full evolution under $H$ in this frame. We assume that the initial state $\rho$ is separable, with the particle and electron baths in the stationary states $\rho_{\rm p}$ and $\rho_{\rm e}$, $[\rho_{\rm p},H_{\rm p}]=[\rho_{\rm e},H_{\rm e}]=0$. We also take the antimagnon and waveguide parts of $\rho$ to commute with $H_{\rm rot}$, such that $\rho$ commutes with $H_{\rm rot}$ and $\mathcal{U}_0(t_0)\rho\,\mathcal{U}_0^{\dagger}(t_0)=\rho$ is the state at $t_0$. Note that this is just bookkeeping to simplify the expressions, and the initial state of the antimagnons and the magnons does not matter for sufficiently large negative $t_0$.

Each bath operator is decomposed into its frequency components,
\begin{equation*}
	O_{b\nu} \equiv \int d\omega\,P_b(\omega)\,O_b\,P_b(\omega+\nu),
\end{equation*}
such that $O_{b\nu}$ lowers the bath energy by $\hbar\nu$. The components satisfy $\int d\nu\,O_{b\nu} = O_b$ by completeness, and the shift $\omega\to\omega-\nu$ gives $O_{b\nu}^{\dagger} = \left( O_b^{\dagger} \right)_{-\nu}$. The free evolution of $O_{b\nu}$, and its integral over $\nu$, are
\begin{equation}
	\begin{aligned}
		e^{iH_bt/\hbar}\,O_{b\nu}\,e^{-iH_bt/\hbar} &= O_{b\nu}e^{-i\nu t}, \\
		\overline{O}_b(t) &= \int d\nu\,O_{b\nu}\,e^{-i\nu t}.
	\end{aligned}
	\label{eq:Odecomp}
\end{equation}

The tilde does not commute with the frequency decomposition, $\left( \tilde O_b \right)_{\nu}\ne\widetilde{\left( O_{b\nu} \right)}$. We decompose first and rotate second, $\tilde O_{b\nu} \equiv \widetilde{\left( O_{b\nu} \right)}$. Thus, $O_{b\nu}$ is treated as a Schr\"odinger operator in its own right, and $\tilde O_{b\nu}(t) = \mathcal{U}_{\rm rot}^{\dagger}(t)\,O_{b\nu}\,\mathcal{U}_{\rm rot}(t)$.

From the equations of motion of $\mathcal{U}(t)$ and $\mathcal{U}_0(t)$, the evolution operator of the frame satisfies $i\hbar\,\dot{\mathcal{U}}_{\rm rot}(t) = H_{\rm eff}(t)\,\mathcal{U}_{\rm rot}(t)$, where the effective Hamiltonian is
\begin{equation}
	H_{\rm eff}(t) = \mathcal{U}_0^{\dagger}(t)\left[ H(t)-H_{\rm rot} \right]\mathcal{U}_0(t).
	\label{eq:Heff}
\end{equation}
Eq.~\eqref{eq:Heff} has the form of a bar, but $H(t)-H_{\rm rot}$ depends on time through the source, while the bar is defined on Schr\"odinger operators. Thus, we write no bar on $H_{\rm eff}$. The tilde operator of a Schr\"odinger operator $X$ satisfies
\begin{equation}
	\frac{d\tilde{X}}{dt} = \frac{i}{\hbar}\,\mathcal{U}_{\rm rot}^{\dagger}(t)\left[ H_{\rm eff}(t), X \right]\mathcal{U}_{\rm rot}(t).
	\label{eq:Xeom}
\end{equation}

Since $H_{\rm AM}^{0} = -\hbar\Omega M^{\dagger}M$, we have $\mathcal{U}_0^{\dagger}(t)\,M^{\dagger}\,\mathcal{U}_0(t) = M^{\dagger}e^{-i\Omega t}$. Together with Eq.~\eqref{eq:Odecomp}, this gives the bath couplings in the frame. In $H_{\rm c}$, the phase of $M^{\dagger}$ cancels that of $m^{\dagger}(k)$, such that $H_{\rm c}$ is stationary in the frame. The effective Hamiltonian is thus
\begin{multline}
	\frac{H_{\rm eff}(t)}{\hbar} = \sum_b\int d\nu\,\left[ M^{\dagger}O_{b\nu}e^{-i(\Omega+\nu)t} + \text{h.c.} \right] + \frac{H_{\rm c}}{\hbar} \\
	{}+ \frac{1}{\hbar}\,\mathcal{U}_0^{\dagger}(t)\left[ H_{\rm wg}(t)-\hbar\Omega\int dk\,m^{\dagger}(k)m(k) \right]\mathcal{U}_0(t).
	\label{eq:Hintrot}
\end{multline}
The last term acts on the waveguide and commutes with $M$ and $O_{b\nu}$. Inserting Eq.~\eqref{eq:Hintrot} into Eq.~\eqref{eq:Xeom} with $X=M$, we get
\begin{equation}
	\frac{d\tilde M}{dt} = -i\sum_b\int d\nu\,\tilde O_{b\nu}(t)\,e^{-i(\Omega+\nu)t} - i\int dk\,g(k)\,\tilde m^{\dagger}(k,t).
\end{equation}
For $X=O_{b\nu}$, the term $H_{\rm c}$ drops out, since it commutes with the bath operators. Since operators of different baths commute, the bath sum becomes,
\begin{multline}
	\frac{d\tilde O_{b\nu}}{dt} = -i\int d\nu'\,\left\{ \tilde M^{\dagger}(t)\left[ \tilde O_{b\nu},\tilde O_{b\nu'} \right](t) e^{-i(\Omega+\nu')t} \right. \\
	\left. {}+ \tilde M(t)\left[ \tilde O_{b\nu},\tilde O_{b\nu'}^{\dagger} \right](t) e^{+i(\Omega+\nu')t} \right\}.
	\label{eq:Oexact}
\end{multline}
Integrating Eq.~\eqref{eq:Oexact} from the preparation time $t_0$, where the tilde is trivial ($\tilde O_{b\nu}(t_0) = O_{b\nu}$), we get
\begin{multline}
	\tilde{O}_{b\nu}(t) = O_{b\nu} \\
	{}- i\int_{t_0}^{t}dt'\int d\nu'\,\left\{ \tilde M^{\dagger}(t')\left[ \tilde O_{b\nu},\tilde O_{b\nu'} \right](t')e^{-i(\Omega+\nu')t'} \right. \\
	\left. {}+ \tilde M(t')\left[ \tilde O_{b\nu},\tilde O_{b\nu'}^{\dagger} \right](t')e^{+i(\Omega+\nu')t'} \right\}.
\end{multline}
We insert this into the equation of $\tilde M$. Since $\tilde M$ and $\tilde O_{b\nu}$ commute at equal times, the kernels can be moved to the left, and we obtain
\begin{equation}
	\frac{d\tilde{M}}{dt} = \sum_{b}\mathcal{L}_{b}(t) - i\int dk\,g(k)\,\tilde m^{\dagger}(k,t),
	\label{eq:channelsum-app}
\end{equation}
with the Langevin term of each bath,
\begin{multline}
	\mathcal{L}_b(t) = -N_b(t) \\
	{}- \int_{t_0}^{t}dt'\,\left[ \tilde{J}_b(t,t') \tilde M^{\dagger}(t') + \tilde{K}_b(t,t') \tilde M(t') \right].
	\label{eq:memory}
\end{multline}
The noise operator is
\begin{equation}
	N_b(t) = i\int d\nu\,O_{b\nu}\,e^{-i(\Omega+\nu)t} = i\,\overline{O}_b(t)\,e^{-i\Omega t}.
	\label{eq:Ndef}
\end{equation}
The memory kernels are given by the Schr\"odinger-picture objects
\begin{equation}
	\begin{aligned}
		K_b(t,t') &= \int d\nu\,d\nu'\,\left[ O_{b\nu} ,O_{b\nu'}^{\dagger} \right]e^{+i(\Omega+\nu')t'} e^{-i(\Omega+\nu)t}, \\
		J_b(t,t') &= \int d\nu\,d\nu'\,\left[ O_{b\nu}, O_{b\nu'} \right]e^{-i(\Omega+\nu')t'} e^{-i(\Omega+\nu)t},
	\end{aligned}
\end{equation}
and the tilde on a two-time object acts on its second time argument, $\tilde{X}(t,t') = \mathcal{U}_{\rm rot}^{\dagger}(t') X(t,t') \mathcal{U}_{\rm rot}(t')$. Carrying out the $\nu$ integrals with Eq.~\eqref{eq:Odecomp}, the kernels read
\begin{equation}
	\begin{aligned}
		K_b(t,t') &= \left[ \overline{O}_{b}(t) , \overline{O}_{b}^{\dagger}(t') \right] e^{-i\Omega(t-t')}, \\
		J_b(t,t') &= \left[ \overline{O}_{b}(t), \overline{O}_{b}(t') \right] e^{-i\Omega(t+t')}.
	\end{aligned}
	\label{eq:kernels-app}
\end{equation}
Comparing with Eq.~\eqref{eq:Ndef}, the noise commutators are given by the same kernels,
\begin{equation}
	\begin{aligned}
		\left[ N_b(t), N_b^{\dagger}(t') \right] &= K_b(t,t'), \\
		\left[ N_b(t), N_b(t') \right] &= -J_b(t,t'),
	\end{aligned}
	\label{eq:noisecomm-app}
\end{equation}
and the cross-bath commutators vanish.

For both baths of Apps.~\ref{app:pbath} and \ref{app:electrons}, $J_b(t,t')=0$. For a stationary bath, the commutator depends on $t-t'$ alone, and we write $K_b(t,t') = K_b(t-t')$. When $K_b$ is a $c$-number, which holds for the particle bath and, after the averaging of Eq.~\eqref{eq:Keav}, for the electron bath, the commutator form of the kernels gives $K_b^*(-s) = K_b(s)$. Thus, $\mathrm{Re}\,K_b$ is even and $\mathrm{Im}\,K_b$ is odd, and the half-line integral splits as
\begin{equation}
	\int_{0}^{\infty}ds\,K_b(s) = \frac{1}{2}\int_{-\infty}^{\infty}ds\,K_b(s) + i\int_{0}^{\infty}ds\,\mathrm{Im}\,K_b(s).
\end{equation}
The first term gives gain or decay, and the second a frequency shift, which we absorb into $\Omega$.

We make the Markovian approximation. Writing $t'=t-s$, the memory integral runs over $0<s<t-t_0$, which extends over the half-line since $t-t_0$ is long compared with the width of $K_b$. We replace $\tilde M(t-s)\to\tilde M(t)$ under the memory integral, such that each $K_b$ acts as a $\delta$ function of the same weight. The Langevin term then becomes
\begin{equation}
	\mathcal{L}_b(t) = -N_b(t) - \frac{\Gamma_b}{2}\tilde M(t),
	\label{eq:Lmarkov-app}
\end{equation}
where the rate of bath $b$ is
\begin{equation}
	\Gamma_b = \int_{-\infty}^{\infty} ds\,K_b(s).
	\label{eq:markov-app}
\end{equation}
The noise commutator is the kernel $K_b$ itself, and the same step gives
\begin{equation}
	[N_b(t), N_b^{\dagger}(t')] \approx \Gamma_b \delta(t-t').
\end{equation}
We state the conditions for this step for each bath in Apps.~\ref{app:pbath} and \ref{app:electrons}.

\section{Particle bath}
\label{app:pbath}

In this appendix, we derive the kernel, the rate, and the noise correlators of the particle bath, Eqs.~\eqref{eq:Kp}, \eqref{eq:gammap}, and \eqref{eq:Npcorr}, used in Sec.~\ref{sec:open:pbath}.

The bath internal to the particle is assumed to be bosonic, with modes $b_{\omega}$ of positive frequency $\omega$ and $[b_{\omega},b_{\omega'}^{\dagger}]=\delta(\omega-\omega')$. Its coupling to the antimagnons is
\begin{equation}
	V_{\rm p} = \hbar\int d\omega\,\left[ g_{\rm p}(\omega)\, M b_{\omega} + g_{\rm p}^{*}(\omega)\, M^{\dagger}b_{\omega}^{\dagger} \right],
\end{equation}
where $g_{\rm p}(\omega)$ is the coupling of the bath to the mode. It has the form $V_b = \hbar(M^{\dagger}O_b + MO_b^{\dagger})$ of App.~\ref{app:eom}, with $O_{\rm p} = \int d\omega\,g_{\rm p}^{*}(\omega) b_{\omega}^{\dagger}$. The bath Hamiltonian $H_{\rm p} = \hbar\int d\omega\,\omega\, b_{\omega}^{\dagger}b_{\omega}$ gives $\overline{b}_{\omega}(t) = b_{\omega}e^{-i\omega t}$, and thus
\begin{equation}
	\overline{O}_{\rm p}(t) = \int d\omega\,g_{\rm p}^{*}(\omega)\, b_{\omega}^{\dagger}e^{i\omega t}.
\end{equation}
Since $\overline{O}_{\rm p}$ is a superposition of creation operators, $\left[ \overline{O}_{\rm p}(t),\overline{O}_{\rm p}(t') \right]=0$ and $J_{\rm p}=0$. The other commutator is
\begin{equation}
	\left[ \overline{O}_{\rm p}(t), \overline{O}_{\rm p}^{\dagger}(t') \right] = -\int d\omega\,\left| g_{\rm p}(\omega) \right|^{2}e^{i\omega(t-t')},
\end{equation}
which is a $c$-number and a function of $t-t'$. With $s = t-t'$, the kernel of Eq.~\eqref{eq:kernels-app} is
\begin{equation}
	K_{\rm p}(s) = -\int d\omega\,\left| g_{\rm p}(\omega) \right|^{2} e^{-i(\Omega-\omega)s}.
	\label{eq:Kp-app}
\end{equation}
The $s$ integral gives $2\pi\delta(\Omega-\omega)$, and the rate of Eq.~\eqref{eq:markov-app} is
\begin{equation}
	\int ds\,K_{\rm p}(s) = -2\pi\left| g_{\rm p}(\Omega) \right|^{2} \equiv -\gamma_{\rm p}.
	\label{eq:gammap-app}
\end{equation}
The Markovian step of Eq.~\eqref{eq:Lmarkov-app} depends on the \emph{width} of $K_{\rm p}$. The kernel is the Fourier transform of $\left| g_{\rm p}(\omega) \right|^{2}$, and therefore nonzero for $|s|\lesssim1/W_{\rm p}$, where $W_{\rm p}$ is the scale over which $\left| g_{\rm p} \right|^{2}$ varies about $\Omega$. Thus, we require $\gamma_{\rm p}\ll W_{\rm p}$.

From Eq.~\eqref{eq:Ndef}, the noise operator of this channel is
\begin{equation}
	N_{\rm p}(t) = i\int d\omega\,g_{\rm p}^{*}(\omega) b_{\omega}^{\dagger} e^{-i(\Omega-\omega)t}.
\end{equation}
We take the bath in a Gibbs state at temperature $T_{\rm p}$. Then $\langle b_{\omega} \rangle = 0$, $\langle b_{\omega}^{\dagger}b_{\omega'}\rangle = \delta(\omega-\omega')\,n_B(\omega,T_{\rm p})$ and $\langle b_{\omega}b_{\omega'}^{\dagger}\rangle = \delta(\omega-\omega')\left[ n_B(\omega,T_{\rm p})+1 \right]$, with the Bose function $n_B(\omega,T) = [e^{\hbar\omega/k_BT}-1]^{-1}$. Thus,
\begin{equation}
	\begin{aligned}
		\left\langle N_{\rm p}^{\dagger}(t')N_{\rm p}(t) \right\rangle &= \int d\omega\,\left| g_{\rm p}(\omega) \right|^{2}\left[ n_B(\omega,T_{\rm p})+1 \right] \\
		&\quad\times e^{i(\Omega-\omega)(t'-t)}, \\
		\left\langle N_{\rm p}(t)N_{\rm p}^{\dagger}(t') \right\rangle &= \int d\omega\,\left| g_{\rm p}(\omega) \right|^{2}\,n_B(\omega,T_{\rm p})\,e^{i(\Omega-\omega)(t'-t)}.
	\end{aligned}
\end{equation}
We assume $\Gamma\ll W_{\rm p}$, with $\Gamma$ the net antimagnon linewidth defined below, such that $\left| g_{\rm p} \right|^{2}$ is flat over a range $\Gamma$ about $\Omega$. Over the same range, the Bose function changes by
\begin{equation}
	n_B(\Omega + \Gamma, T_{\rm p}) - n_B(\Omega - \Gamma, T_{\rm p}) \approx -\frac{2\hbar\Gamma}{k_B T_{\rm p}}\, n_B(n_B+1),
\end{equation}
with $n_B$ on the right evaluated at $\Omega$. The correlator $\langle N_{\rm p}^{\dagger}N_{\rm p}\rangle$ is set by $n_B+1$. We assume that the change is small compared with it, $(2\hbar\Gamma/k_BT_{\rm p})\,n_B \ll 1$, such that the $\omega$ integrals give $\delta$ functions in time. Since $n_B\le k_BT_{\rm p}/\hbar\Omega$, this holds for $\Gamma\ll\Omega$ at any temperature. The correlators then become
\begin{equation}
	\begin{aligned}
		\left\langle N_{\rm p}^{\dagger}(t')N_{\rm p}(t) \right\rangle &= \gamma_{\rm p}\left( n_{\rm p}+1 \right)\delta(t-t'), \\
		\left\langle N_{\rm p}(t)N_{\rm p}^{\dagger}(t') \right\rangle &= \gamma_{\rm p}\, n_{\rm p}\,\delta(t-t'),
	\end{aligned}
	\label{eq:Npcorr-app}
\end{equation}
with $n_{\rm p} = n_B(\Omega,T_{\rm p})$.

\section{Electron bath}
\label{app:electrons}

In this appendix, we derive the mean kernel, the rate $\gamma_{\rm e}$, and the noise correlators of the electron channel, Eqs.~\eqref{eq:Kemain}, \eqref{eq:gammae-main}, and \eqref{eq:Necorrmain}, together with the coarse-graining argument that replaces $K_{\rm e}$ by its mean, used in Sec.~\ref{sec:open:ebath}.

The electronic modes, with the annihilation operators $f_{\alpha}$, are labeled by their spin and wavevector, collected into a single Greek index. Their coupling to the antimagnons is
\begin{equation}
	V_{\rm e} = \hbar\int d\alpha\,d\beta\,\left( g_{\alpha\beta}f_{\alpha}^{\dagger}f_{\beta}M^{\dagger} + \text{h.c.} \right),
\end{equation}
which gives the bath operator $O_{\rm e} = \int d\alpha\,d\beta\,g_{\alpha\beta}f_{\alpha}^{\dagger}f_{\beta}$. Here $\int d\alpha$ sums the spin and integrates the wavevector, and $\left\{ f_{\alpha},f_{\beta}^{\dagger} \right\} = \delta(\alpha,\beta)$ carries a Kronecker delta on the spin. Creating an antimagnon raises the spin component $S_p^{z}$ of the particle. Thus, $g_{\alpha\beta}$ is nonzero only for $\alpha$ down and $\beta$ up, and $g_{\alpha\alpha}=0$.

The electrons are assumed to be in the spin-resolved grand canonical state
\begin{equation}
	\rho_{\rm e} \propto \exp\left[ -\beta_{\rm e}\left( H_{\rm e}/\hbar - \mu_{\uparrow}N_{\uparrow} - \mu_{\downarrow}N_{\downarrow} \right) \right],
	\label{eq:ggibbs-app}
\end{equation}
where $H_{\rm e}$ is the Hamiltonian of the electrons, which includes their band structure and dissipation, $N_{\sigma}$ the number of electrons of spin $\sigma$, $\mu_{\sigma}$ their electrochemical potential, and $\beta_{\rm e} \equiv \hbar/k_BT_{\rm e}$, with $T_{\rm e}$ the electron temperature common to both spins. By the Kubo--Martin--Schwinger condition, the occupation of a state of spin $\sigma$ at energy $\varepsilon$ is the Fermi function~\cite{Kubo1957,MartinSchwinger1959}
\begin{equation}
	n_{\sigma}(\varepsilon) = n_F\!\left( \varepsilon-\mu_{\sigma},T_{\rm e} \right) = \frac{1}{e^{\beta_{\rm e}\left( \varepsilon-\mu_{\sigma} \right)}+1}.
	\label{eq:fermi}
\end{equation}
The two Fermi functions are displaced against each other by the spin accumulation $\mu_s \equiv \mu_{\downarrow}-\mu_{\uparrow}$, which takes any value in Eq.~\eqref{eq:ggibbs-app}. The time correlators are
\begin{equation}
	\begin{aligned}
		\left\langle \overline{f}_{\alpha'}^{\dagger}(t')\overline{f}_{\alpha}(t) \right\rangle &= \delta(\alpha,\alpha')\int d\varepsilon\,A_{\alpha}(\varepsilon)\,n_{\sigma_{\alpha}}(\varepsilon)\,e^{-i\varepsilon(t-t')}, \\
		\left\langle \overline{f}_{\alpha}(t)\overline{f}_{\alpha'}^{\dagger}(t') \right\rangle &= \delta(\alpha,\alpha')\int d\varepsilon\,A_{\alpha}(\varepsilon)\left[ 1-n_{\sigma_{\alpha}}(\varepsilon) \right] \\
		&\quad\times e^{-i\varepsilon(t-t')},
	\end{aligned}
\end{equation}
where $\sigma_{\alpha}$ is the spin of $\alpha$, and $A_{\alpha}$ the spectral weight of mode $\alpha$, normalized as $\int d\varepsilon\,A_{\alpha}(\varepsilon) = 1$. Since the state is stationary, both orderings are functions of $t-t'$. They share the weight $A_{\alpha}$, with the occupations $n_{\sigma_{\alpha}}$ and $1-n_{\sigma_{\alpha}}$ of Eq.~\eqref{eq:fermi}. The model inputs are the common scale $\kappa_{\rm el}$ on which the $A_{\alpha}$ vary, and the diagonality in the mode labels, which follows from the random-phase approximation that eliminates the inter-mode scattering.

We assume that the electrons dissipate fast, $\kappa_{\rm el}\gg\Omega$. The mean of the kernel $K_{\rm e}(t,t')$ of Eq.~\eqref{eq:kernels-app} is
\begin{multline}
	\braket{K_{\rm e}(t,t')} = e^{-i\Omega(t-t')} \int d\alpha\,d\beta\,d\alpha'\,d\beta'\,g_{\alpha\beta} g^*_{\alpha'\beta'} \\
	\times \left\langle \left[\overline{f}_{\alpha}^{\dagger}(t) \overline{f}_{\beta}(t), \overline{f}_{\beta'}^{\dagger}(t')\overline{f}_{\alpha'}(t')\right] \right\rangle.
\end{multline}
We assume that Wick's theorem holds for the electronic state, such that four-point averages factorize into the two-point correlators above. Explicitly,
\begin{multline}
	\left\langle \overline{f}_{\alpha}^{\dagger}(t) \overline{f}_{\beta}(t) \overline{f}_{\beta'}^{\dagger}(t')\overline{f}_{\alpha'}(t') \right\rangle = \delta(\alpha,\beta) \delta(\alpha',\beta') \bar n_{\alpha} \bar n_{\alpha'} \\
	{}+ \delta(\alpha,\alpha') \delta(\beta,\beta') \int d\varepsilon\,d\varepsilon'\,A_{\alpha}(\varepsilon)A_{\beta}(\varepsilon') \\
	\times\, n_{\downarrow}(\varepsilon)\left[ 1-n_{\uparrow}(\varepsilon') \right] e^{i(\varepsilon-\varepsilon')(t-t')},
\end{multline}
where $\bar n_{\alpha} = \int d\varepsilon\,A_{\alpha}(\varepsilon)n_{\sigma_{\alpha}}(\varepsilon)$. Since $g_{\alpha\alpha} = 0$, the first term does not contribute to the integral of $\langle K_{\rm e} \rangle$. The second term of the commutator gives the same expression with the replacement
\begin{equation}
	n_{\downarrow}(\varepsilon)\left[ 1-n_{\uparrow}(\varepsilon') \right] \rightarrow n_{\uparrow}(\varepsilon')\left[ 1-n_{\downarrow}(\varepsilon) \right].
\end{equation}
Thus,
\begin{multline}
	\braket{K_{\rm e}(t,t')} = \int d\alpha\,d\beta\,\left| g_{\alpha\beta} \right|^{2} \int d\varepsilon\,d\varepsilon'\,A_{\alpha}(\varepsilon)A_{\beta}(\varepsilon') \\
	\times \left[ n_{\downarrow}(\varepsilon) - n_{\uparrow}(\varepsilon') \right] e^{-i(\Omega-\varepsilon+\varepsilon')(t-t')}.
	\label{eq:Kemean}
\end{multline}

To compare the fluctuations to the mean, we find the second-order correlation function of $K_{\rm e}$, which has the form $\braket{K_{\rm e}(t,t') K_{\rm e}(t-u, t'-u)}$. It requires the average of the product
\begin{multline}
	\left[\overline{f}_{\alpha}^{\dagger}(t) \overline{f}_{\beta}(t), \overline{f}_{\beta'}^{\dagger}(t')\overline{f}_{\alpha'}(t')\right] \\
	\times \left[\overline{f}_{\mu}^{\dagger}(t-u) \overline{f}_{\nu}(t-u), \overline{f}_{\nu'}^{\dagger}(t'-u)\overline{f}_{\mu'}(t'-u)\right].
\end{multline}
In this product, $\alpha, \alpha', \mu, \mu'$ are down-spin and the others are up-spin. Each down-spin creation operator, $\overline{f}_{\alpha}^{\dagger}$ or $\overline{f}_{\mu}^{\dagger}$, contracts with one of the down-spin annihilation operators, $\overline{f}_{\alpha'}$ or $\overline{f}_{\mu'}$. Thus, the down-spin contractions are
\begin{equation}
	(\alpha,\alpha')(\mu,\mu'),\ (\alpha,\mu')(\mu,\alpha'),
\end{equation}
and similarly for up-spin. The contraction $(\alpha,\alpha')(\mu,\mu')(\beta,\beta')(\nu,\nu')$ gives $\braket{K_{\rm e}(t,t')} \braket{K_{\rm e}(t-u, t'-u)}$, the product of the means. The fully crossed contraction $(\alpha,\mu')(\mu,\alpha')(\beta,\nu')(\nu,\beta')$ vanishes. The product of the two commutators has four terms, two with each sign, and under this contraction all four reduce to the same average.

The two contractions that contribute to the variance are thus $(\alpha,\mu')(\mu,\alpha')(\beta,\beta')(\nu,\nu')$ and $(\alpha,\alpha')(\mu,\mu')(\beta,\nu')(\nu,\beta')$. We do not write them out. Both decay in $u$ on the scale $\kappa_{\rm el}$ of the weights $A_{\alpha}$. Each is a product of single-particle correlators of one ordering, with factors such as $n(\varepsilon)\left[ 1-n(\varepsilon') \right]$, and thus keeps the step of the Fermi functions. At $T_{\rm e}\to0$, this step adds a tail of order $u^{-2}$. We expect this tail to leave the estimate below unchanged in order of magnitude, since it is integrable. We assume that $|g_{\alpha\beta}|$ is of the same order of magnitude over the contributing states, such that at $u=0$ the variance is of order $\braket{K_{\rm e}(t,t')}^2$. Thus, the standard deviation of $K_{\rm e}$ is comparable to its mean, and the fluctuations about the mean are not small.

However, these fluctuations decay on the electronic scale, which is fast compared with the antimagnon time scale. We therefore coarse-grain the kernel over a window $\Delta t$,
\begin{equation}
	K^{\rm av}_{\rm e}(t,t') = \frac{1}{\Delta t}\int_0^{\Delta t} du\,K_{\rm e}(t-u, t'-u).
	\label{eq:Keav}
\end{equation}
Its mean is unchanged, since the mean of $K_{\rm e}(t,t')$ is a function of $t-t'$. Its variance is reduced by the decay of the correlation function in $u$, and we estimate
\begin{equation}
	\left\langle \left(K^{\rm av}_{\rm e}(t,t')\right)^{2} \right\rangle - \left\langle K^{\rm av}_{\rm e}(t,t') \right\rangle^{2} \sim \frac{1}{\kappa_{\rm el}\Delta t} \left\langle K^{\rm av}_{\rm e}(t,t') \right\rangle^{2}.
\end{equation}
Thus, the standard deviation of $K^{\rm av}_{\rm e}$ is smaller than its mean by a factor $\left( \kappa_{\rm el}\Delta t \right)^{-1/2}$. The antimagnons do not resolve the coarse-graining provided $\gamma_{\rm e}\Delta t \ll 1$. Since $\kappa_{\rm el} \gg \Omega \gg \gamma_{\rm e}$, a window with $\kappa_{\rm el}^{-1} \ll \Delta t \ll \gamma_{\rm e}^{-1}$ exists. Thus, we replace $K_{\rm e}$ by its mean, Eq.~\eqref{eq:Kemean}.

The same argument applies to $J_{\rm e}$, whose mean is Eq.~\eqref{eq:Kemean} with $\left| g_{\alpha\beta} \right|^{2} \rightarrow g_{\alpha\beta}g_{\beta\alpha}$. This mean vanishes, since the scattering runs from up-spin to down-spin, and $g_{\alpha\beta}$ and $g_{\beta\alpha}$ cannot both be nonzero.

Substituting $\varepsilon' = \varepsilon-\omega$ and $s = t-t'$, we write the mean in Eq.~\eqref{eq:Kemean} in terms of the energy-resolved spin-flip emission rate $\mathcal{R}$,
\begin{equation}
	\begin{aligned}
		\mathcal{R}(\varepsilon,\omega) &= \int d\alpha\,d\beta\,\left| g_{\alpha\beta} \right|^{2} A_{\alpha}(\varepsilon)A_{\beta}(\varepsilon-\omega), \\
		\braket{K_{\rm e}(s)} &= \int d\varepsilon\,d\omega\,\mathcal{R}(\varepsilon,\omega)\left[ n_{\downarrow}(\varepsilon) - n_{\uparrow}(\varepsilon-\omega) \right]e^{-i(\Omega-\omega)s}.
	\end{aligned}
	\label{eq:Kesplit}
\end{equation}
The decay rate, defined in Eq.~\eqref{eq:markov-app}, is then
\begin{multline}
	\int_{-\infty}^{\infty} ds\,\braket{K_{\rm e}(s)} \\
	= 2\pi \int d\varepsilon\,\mathcal{R}(\varepsilon,\Omega)\left[ n_{\downarrow}(\varepsilon) - n_{\uparrow}(\varepsilon-\Omega) \right],
\end{multline}
where the $s$ integral gives $2\pi\delta(\Omega-\omega)$. The occupation difference is confined to a window $\max\left( k_BT_{\rm e}/\hbar,\left| \mu_s-\Omega \right| \right)$ about the Fermi level, much smaller than the Fermi frequency $\varepsilon_F$. We thus assume that $\mathcal{R}$ is constant across this window, and replace $\mathcal{R}(\varepsilon,\Omega)$ by $\mathcal{R}(\varepsilon_F,\Omega)$.
The Fermi--Dirac distribution satisfies
\begin{equation}
	\int d\varepsilon\,\left[ n_F(\varepsilon-\varepsilon', T) - n_F(\varepsilon, T) \right] = \varepsilon',
	\label{iden:area}
\end{equation}
at any temperature. Thus, the occupation difference integrates to $\mu_s-\Omega$, and the rate is
\begin{equation}
	\gamma_{\rm e} = 2\pi\mathcal{R}(\varepsilon_F,\Omega)\left( \mu_s-\Omega \right) \equiv \alpha_{\rm sp}\left( \mu_s-\Omega \right).
	\label{eq:gammae}
\end{equation}
The electron channel thus enters Eq.~\eqref{eq:markov-app} with the positive sign, $\Gamma_b \rightarrow +\gamma_{\rm e}$. The coefficient $\alpha_{\rm sp} = 2\pi\mathcal{R}(\varepsilon_F,\Omega)$ is identified with the measured spin-pumping enhancement of the linewidth. As $\langle K_{\rm e} \rangle$ decays on the time scale of $\kappa_{\rm el}$, the Markovian approximation is trivially justified.

The noise correlators follow from the same expansion. We compute their spectra and show that they are flat over the antimagnon response, such that the correlators are white on the time scale of the antimagnons. From Eq.~\eqref{eq:Ndef}, $N_{\rm e}(t) = ie^{-i\Omega t}\overline{O}_{\rm e}(t)$, and thus
\begin{multline}
	\braket{N_{\rm e}^{\dagger}(t')N_{\rm e}(t)} = e^{-i\Omega(t-t')}\braket{\overline{O}_{\rm e}^{\dagger}(t')\overline{O}_{\rm e}(t)} \\
	= \int d\varepsilon\,d\omega\,\mathcal{R}(\varepsilon,\omega)\,n_{\uparrow}(\varepsilon-\omega)\left[ 1-n_{\downarrow}(\varepsilon) \right]e^{-i(\Omega-\omega)(t-t')}.
	\label{Ncorr:el:exp}
\end{multline}
The Fourier transform of Eq.~\eqref{Ncorr:el:exp} at frequency $\Omega+\xi$ selects the energy transfer $\omega=\Omega+\xi$. Replacing $\mathcal{R}(\varepsilon,\Omega+\xi)$ by $\mathcal{R}(\varepsilon_F,\Omega+\xi)$ for $|\xi|\lesssim\Gamma$, as for $\gamma_{\rm e}$, the transform is $2\pi\mathcal{R}(\varepsilon_F,\Omega+\xi)P^{-}(\Omega+\xi)$, where
\begin{multline}
	P^{-}(\omega) = \int d\varepsilon\,n_{\uparrow}(\varepsilon-\omega)\left[ 1-n_{\downarrow}(\varepsilon) \right] \\
	= (\mu_s - \omega)\,n_B(\mu_s - \omega,T_{\rm e}).
\end{multline}
For completeness, we give the derivation. Shifting the energy by $\omega+\mu_{\uparrow}$, we write the integral in terms of the Fermi--Dirac distribution at $T_{\rm e}$,
\begin{equation}
	P^-(\omega) = \int d\varepsilon\,n_F(\varepsilon) \left[ 1-n_F(\varepsilon - \mu_s + \omega) \right].
\end{equation}
For any displacement $\delta \varepsilon$, the distribution satisfies
\begin{equation}
	\left( 1-e^{-\beta_{\rm e}\delta \varepsilon} \right)n_F(u)\left[ 1-n_F(u+\delta\varepsilon) \right] = n_F(u)-n_F(u+\delta\varepsilon).
\end{equation}
Setting $\delta\varepsilon = \omega-\mu_s$ and integrating over $u$ with Eq.~\eqref{iden:area}, we obtain
\begin{equation}
	P^-(\omega) = \frac{\omega-\mu_s}{1-e^{\beta_{\rm e}(\mu_s-\omega)}} = \frac{\mu_s-\omega}{e^{\beta_{\rm e}(\mu_s-\omega)}-1},
\end{equation}
which is the result.

The correlators act as $\delta$ functions on the antimagnon time scale when their transforms are flat over the band of the response, $|\xi|\lesssim\Gamma$. Since $[N_{\rm e}(t),N_{\rm e}^{\dagger}(t')] = K_{\rm e}(t,t')$, the transform of $\braket{N_{\rm e}(t)N_{\rm e}^{\dagger}(t')}$ adds that of the mean $\braket{K_{\rm e}}$, $2\pi\mathcal{R}(\varepsilon_F,\Omega+\xi)(\mu_s-\Omega-\xi)$, to that of Eq.~\eqref{Ncorr:el:exp}, and is
\begin{equation}
	2\pi\mathcal{R}(\varepsilon_F,\Omega+\xi)\left( \mu_s-\Omega-\xi \right)\left[ n_B(\mu_s-\Omega-\xi,T_{\rm e})+1 \right].
\end{equation}
With $x=\mu_s-\Omega-\xi$, $x\,n_B(x,T_{\rm e})$ decreases and $x\left[ n_B(x,T_{\rm e})+1 \right]$ increases with $x$, both at a slope of at most one. Over the band, both transforms thus change by of order $2\pi\mathcal{R}(\varepsilon_F,\Omega)\Gamma$. The larger of the two is at least $2\pi\mathcal{R}(\varepsilon_F,\Omega)\max(|\mu_s-\Omega|,k_BT_{\rm e}/\hbar)$. Thus, the correlators are white for $\Gamma\ll|\mu_s-\Omega|$. This holds since $0<\Gamma<\gamma_{\rm e}$ for stable antimagnons [Eq.~\eqref{eq:Gamma}], and $\gamma_{\rm e}\ll|\mu_s-\Omega|$ for $\alpha_{\rm sp}\ll1$. Unlike the mean, both transforms keep the step of the Fermi functions, as a kink at $\xi=\mu_s-\Omega$ rounded on the scale $k_BT_{\rm e}/\hbar$. Hence, at $T_{\rm e}\to0$, the correlators decay algebraically in $t-t'$. Their whiteness on the antimagnon time scale does not require a short correlation time, since the band of the response lies a distance $|\mu_s-\Omega|\gg\Gamma$ from the kink.

Evaluating the transforms at $\xi=0$ with Eq.~\eqref{eq:gammae}, we obtain
\begin{equation}
	\begin{aligned}
		\braket{N_{\rm e}^{\dagger}(t')N_{\rm e}(t)} &= \gamma_{\rm e}\,n_{\rm e}\,\delta(t-t'), \\
		\braket{N_{\rm e}(t)N_{\rm e}^{\dagger}(t')} &= \gamma_{\rm e}\left( 1+n_{\rm e} \right)\delta(t-t'),
	\end{aligned}
	\label{eq:Necorr}
\end{equation}
where $n_{\rm e} \equiv n_B(\mu_s-\Omega,T_{\rm e})$.

\section{Waveguide response}
\label{app:response}

In this appendix, we derive the response and the noise at the detector for arbitrary profiles of the source and the detector, used in Secs.~\ref{sec:signal:gain} and \ref{sec:signal:response}.

The total Hamiltonian is $H = H_{\rm AM} + H_{\rm wg} + H_{\rm c}$. The antimagnon block $H_{\rm AM}$ contains the antimagnon mode $M$ of the particle, with $[M,M^{\dagger}]=1$ and $H_{\rm AM}^{0} = -\hbar\Omega M^{\dagger}M$, together with the particle bath and the electron bath of Apps.~\ref{app:eom}--\ref{app:electrons}. The waveguide block is $H_{\rm wg} = H_{\rm wg}^{0} + H_{\rm wg}^{\rm diss} + H_{\rm wg}^{\rm src}(t)$. Its conservative part is $H_{\rm wg}^{0} = \hbar\int dk\,\omega_k\,m^{\dagger}(k)m(k)$, where $\omega_k$ are the frequencies of the magnons, whose operators satisfy $[m(k),m^{\dagger}(k')] = \delta(k-k')$. The dissipation $H_{\rm wg}^{\rm diss}$ of the waveguide is not specified. The particle sits at $x=0$ and couples to the waveguide through
\begin{equation}
	H_{\rm c} = \hbar \int dk\,\left( g(k)\, m^{\dagger}(k) M^{\dagger} + \text{h.c.} \right),
	\label{eq:Hc-app}
\end{equation}
which creates and annihilates magnon--antimagnon pairs, with $g(k)$ the coupling to the mode $k$. We consider a pulsed source at frequency $\Omega+\Delta$, which enters the waveguide block through the source term
\begin{equation}
	H_{\rm wg}^{\rm src}(t) =\hbar\mathcal{E}^{*}e^{i(\Omega+\Delta) t}\int dx\,\phi_s^{*}(x+x_s)\,m(x) + \text{h.c.},
	\label{eq:src-app}
\end{equation}
for $0<t<t_{\rm in}$ and zero otherwise, where $\mathcal{E}$ is the amplitude of the drive, $\phi_s(x)$ a localized function with support within $|x|<w_s$, and $m(x) = \int dk\,e^{ikx}m(k)/\sqrt{2\pi}$ the position-dependent magnon operator. This is the convention of the Fourier transform in this appendix and in App.~\ref{app:selective}, for operators and profiles alike. We assume a normalized shape, $\int dx\,|\phi_s(x)|^2 = 1$. Writing $\Phi_s$ for the transform of the shifted profile $\phi_s(x+x_s)$, the source term reads
\begin{equation}
	H_{\rm wg}^{\rm src}(t) = \hbar\mathcal{E}^{*}e^{i(\Omega+\Delta) t}\int dk\,\Phi_s^{*}(k)\,m(k) + \text{h.c.},
\end{equation}
with $\Phi_s(k) = \phi_s(k)e^{ikx_s}$. Its conjugate carries the displacement phase $e^{-ikx_s}$ of a source at $x=-x_s$.

The outgoing waves are read by a detector at $x_d$,
\begin{equation}
	m_d = \int dx\,\phi_d^{*}(x-x_d)\,m(x) = \int dk\,\Phi_d^{*}(k)\, m(k),
	\label{eq:mobsnorm}
\end{equation}
where $\phi_d(x)$ is localized with support within $|x| < w_d$, and $\Phi_d(k) = \phi_d(k)e^{-ikx_d}$. Both definitions are inner products. By Parseval's theorem, the normalization $\int dx\,\left| \phi_d \right|^{2} = 1$ gives the commutation relation $[m_d, m_d^{\dagger}] = \int dk\,\left| \Phi_d \right|^{2} = 1$.

We work in the frame of App.~\ref{app:eom}, generated by $H_{\rm rot} = H_{\rm AM}^{0} + \hbar\Omega\int dk\,m^{\dagger}(k)m(k) + H_{\rm p} + H_{\rm e}$, where $H_{\rm p}$ and $H_{\rm e}$ are the Hamiltonians of the two baths. A tilde denotes the full evolution under $H$ in this frame. The equation of motion for the magnons is
\begin{multline}
	\frac{d\tilde m(k)}{dt} = -i\left( \omega_k-\Omega \right)\tilde m(k) - \frac{\kappa_k}{2}\,\tilde m(k) \\
	{}- i g(k)\tilde M^{\dagger} - N_{\rm wg}(k) - i\mathcal{E}\,\Phi_s(k)\,e^{-i\Delta t},
	\label{eq:mkeom}
\end{multline}
with the last term present for $0<t<t_{\rm in}$, where $\kappa_k$ is the damping rate of the waveguide at $k$, added at the level of the equations of motion in place of $H_{\rm wg}^{\rm diss}$, and $N_{\rm wg}(k)$ its noise, with
\begin{equation}
	\begin{aligned}
		\left[ N_{\rm wg}(k,t),N_{\rm wg}^{\dagger}(k',t') \right] &= \kappa_k\,\delta(k-k')\delta(t-t'), \\
		\left\langle N_{\rm wg}^{\dagger}(k,t)N_{\rm wg}(k',t') \right\rangle &= \kappa_k n_k\,\delta(k-k')\delta(t-t').
	\end{aligned}
	\label{eq:Nwg}
\end{equation}
Here, $n_k = n_B(\omega_k,T_{\rm w})$ is the thermal occupation of the waveguide at the temperature $T_{\rm w}$, with $n_B$ the Bose function of App.~\ref{app:pbath}. Writing $\Gamma_{\rm int} \equiv \gamma_{\rm e}-\gamma_{\rm p}$ for the intrinsic rate and $N_{\rm int} \equiv N_{\rm e}+N_{\rm p}$ for the intrinsic noise, with $N_b$ the noise operators of Eq.~\eqref{eq:Ndef}, the equation of motion of $\tilde M^{\dagger}$ is
\begin{equation}
	\frac{d\tilde M^{\dagger}}{dt} = -\frac{\Gamma_{\rm int}}{2}\,\tilde M^{\dagger} + i\int dk\,g^{*}(k)\,\tilde m(k) - N_{\rm int}^{\dagger}(t),
	\label{eq:Meom}
\end{equation}
which is the equation of motion of $\tilde M$ of App.~\ref{app:eom} conjugated, with the waveguide term from $H_{\rm c}$. The electronic and internal baths enter through the Markovian Langevin term of Eq.~\eqref{eq:Lmarkov-app}, with $\Gamma_b\to-\gamma_{\rm p}$ for the particle bath [Eq.~\eqref{eq:gammap-app}] and $\Gamma_b\to+\gamma_{\rm e}$ for the electron bath [Eq.~\eqref{eq:gammae}]. With the noise commutators of App.~\ref{app:eom} and the noise correlators of App.~\ref{app:pbath} and Eq.~\eqref{eq:Necorr}, the intrinsic noise satisfies
\begin{equation}
	\begin{aligned}
		\left[ N_{\rm int}(t),N_{\rm int}^{\dagger}(t') \right] &= \Gamma_{\rm int}\, \delta(t-t'), \\
		\left\langle N_{\rm int}^{\dagger}(t')N_{\rm int}(t) \right\rangle &= \Gamma_{\rm int} n_{\rm int}\,\delta(t-t'), \\
		\left\langle N_{\rm int}(t)N_{\rm int}^{\dagger}(t') \right\rangle &= \Gamma_{\rm int} \left( n_{\rm int}+1 \right)\delta(t-t'),
	\end{aligned}
	\label{eq:Nint}
\end{equation}
with the intrinsic occupation
\begin{equation}
	n_{\rm int} = \frac{\gamma_{\rm e}n_{\rm e} + \gamma_{\rm p}\left( n_{\rm p}+1 \right)}{\gamma_{\rm e} - \gamma_{\rm p}},
	\label{eq:nint-app}
\end{equation}
where $n_{\rm p} = n_B(\Omega,T_{\rm p})$ is the occupation of the particle bath (App.~\ref{app:pbath}) and $n_{\rm e} = n_B(\mu_s-\Omega,T_{\rm e})$ that of the electron bath [Eq.~\eqref{eq:Necorr}]. All squeezing moments vanish.

We Fourier transform in time, $\tilde X(\omega) \equiv \int dt\,e^{i\omega t}\tilde X(t)$, such that $\left( \tilde X(\omega) \right)^{\dagger} = \tilde X^{\dagger}(-\omega)$. We assume that the antimagnon mode coupled to the waveguide is stable, such that the transient of the initial state has decayed before the pulse. The pulse enters through its spectrum
\begin{equation}
	\Pi(\omega) = \int_0^{t_{\rm in}}dt\,e^{i\omega t} = t_{\rm in}\,e^{i\omega t_{\rm in}/2}\,\mathrm{sinc}\!\left( \frac{\omega t_{\rm in}}{2} \right),
	\label{eq:Pi}
\end{equation}
with $\mathrm{sinc}\,u \equiv \sin u/u$. The magnon susceptibility is
\begin{equation}
	\chi_k(\omega) \equiv \frac{1}{\kappa_k/2 + i(\omega_k-\Omega-\omega)},
\end{equation}
and we write the integrals over it as
\begin{equation}
	\mathcal{I}_{\omega}[f(k)] \equiv \int dk\,f(k)\,\chi_k(\omega).
	\label{eq:Iw}
\end{equation}
There are six response functions at one localized object to a disturbance at the same or another object. We label the three objects $\rm p$ (the particle, at $x=0$), $\rm d$ (the detector, at $x=x_d$), and $\rm s$ (the source, at $x=-x_s$), with the first index for the origin and the second for the destination:
\begin{equation}
	\begin{aligned}
		\mathcal{T}_{\rm pp}(\omega) &= \mathcal{I}_{\omega}\!\left[ \left| g(k) \right|^{2} \right], &\quad
		\mathcal{T}_{\rm dd}(\omega) &= \mathcal{I}_{\omega}\!\left[ \left| \Phi_d(k) \right|^{2} \right], \\
		\mathcal{T}_{\rm pd}(\omega) &= \mathcal{I}_{\omega}\!\left[ g(k)\,\Phi_d^{*}(k) \right], &
		\mathcal{T}_{\rm dp}(\omega) &= \mathcal{I}_{\omega}\!\left[ g^{*}(k)\,\Phi_d(k) \right], \\
		\mathcal{T}_{\rm sp}(\omega) &= \mathcal{I}_{\omega}\!\left[ g^{*}(k)\,\Phi_s(k) \right], &
		\mathcal{T}_{\rm sd}(\omega) &= \mathcal{I}_{\omega}\!\left[ \Phi_d^{*}(k)\,\Phi_s(k) \right].
	\end{aligned}
	\label{eq:Tdef}
\end{equation}
In the frequency domain, Eq.~\eqref{eq:mkeom} gives the magnon amplitude
\begin{multline}
	\tilde m(k,\omega) = \chi_k(\omega)\left[ -ig(k)\tilde M^{\dagger}(\omega) - N_{\rm wg}(k,\omega) \right. \\
	\left. {}- i\mathcal{E}\,\Phi_s(k)\,\Pi(\omega-\Delta) \right].
	\label{eq:mkw}
\end{multline}
Inserting Eq.~\eqref{eq:mkw} into the transform of Eq.~\eqref{eq:Meom}, and writing the $k$ integrals with Eq.~\eqref{eq:Iw}, we obtain
\begin{multline}
	\tilde M^{\dagger}(\omega) = \chi_M(\omega)\left[ -N_{\rm int}^{\dagger}(\omega) - i\,\mathcal{I}_{\omega}[g^{*}(k)\,N_{\rm wg}(k,\omega)] \right. \\
	\left. {}+ \mathcal{E}\,\Pi(\omega-\Delta)\,\mathcal{T}_{\rm sp}(\omega) \right],
	\label{eq:Mw}
\end{multline}
where
\begin{equation}
	\chi_M(\omega) \equiv \frac{1}{\dfrac{\Gamma_{\rm int}}{2} - i\omega - \mathcal{T}_{\rm pp}(\omega)}
\end{equation}
is the antimagnon susceptibility, and $\mathcal{T}_{\rm pp}$ the antimagnon self-energy due to the waveguide.

Inserting Eqs.~\eqref{eq:mkw} and \eqref{eq:Mw} into Eq.~\eqref{eq:mobsnorm}, we find
\begin{equation}
	\tilde m_d(\omega) = -i\mathcal{E}\,\Pi(\omega-\Delta)\,G(\omega) + \mathcal{N}(\omega).
	\label{eq:mdw}
\end{equation}
The response is
\begin{equation}
	G(\omega) = \mathcal{T}_{\rm sd}(\omega) + \chi_M(\omega) \mathcal{T}_{\rm sp}(\omega) \mathcal{T}_{\rm pd}(\omega),
	\label{eq:Gw}
\end{equation}
and the noise is
\begin{equation}
	\mathcal{N}(\omega) = i\,\chi_M(\omega)\mathcal{T}_{\rm pd}(\omega) N_{\rm int}^{\dagger}(\omega) - \mathcal{I}_{\omega}\left[G_k(\omega)\,N_{\rm wg}(k,\omega)\right],
	\label{eq:calN}
\end{equation}
where $G_k(\omega) = \Phi_d^{*}(k) + g^*(k) \chi_M(\omega) \mathcal{T}_{\rm pd}(\omega)$. The response contains the direct term $\mathcal{T}_{\rm sd}$ and the stimulated radiation of the antimagnons, $\chi_M\mathcal{T}_{\rm sp}\mathcal{T}_{\rm pd}$.

\subsection{Noise spectral density}
\label{app:response:spectrum}
In this subsection, we derive the spectral density $s_N$ of the noise at the detector. The drive enters Eq.~\eqref{eq:mdw} as a $c$-number, and the noise $\mathcal{N}$ is stationary, with the spectral density
\begin{equation}
	\left\langle \mathcal{N}^{\dagger}(\omega') \mathcal{N}(\omega) \right\rangle = 2\pi\delta(\omega+\omega') s_N(\omega).
\end{equation}
Using the correlators of Eqs.~\eqref{eq:Nwg} and \eqref{eq:Nint} in Eq.~\eqref{eq:calN}, we find
\begin{multline}
	s_N(\omega) = \Gamma_{\rm int}\left( n_{\rm int}+1 \right)\left| \chi_M(\omega) \mathcal{T}_{\rm pd}(\omega) \right|^{2} \\
	{}+ \int dk\,\kappa_k n_k\left| \chi_k(\omega) \right|^{2}\left| G_k(\omega) \right|^{2} .
	\label{eq:SN-gen}
\end{multline}

We assume that the thermal occupation of the waveguide is flat over the linewidth $\kappa_k$ about the resonance $\omega_k=\Omega+\omega$, $\kappa_k\ll\min(k_BT_{\rm w}/\hbar,\Omega+\omega)$, such that $n_k\to n_{\rm w}(\omega)$ in Eq.~\eqref{eq:SN-gen}, with $n_{\rm w}(\omega) \equiv n_B(\Omega+\omega,T_{\rm w})$.

The occupation $n_{\rm w}(\omega)$ then leaves the integral over $k$. Inserting $G_k(\omega)$, the integral contains two diagonal integrals and the cross terms. Using $\kappa_k |\chi_k(\omega)|^2 = \chi_k(\omega) + \chi_k^*(\omega)$, the first diagonal integral is
\begin{equation}
	\int dk\,\kappa_k |\chi_k(\omega)|^2 |\Phi_d(k)|^2 = 2\mathrm{Re}\!\left[ \mathcal{T}_{\rm dd}(\omega) \right].
\end{equation}
Similarly,
\begin{equation}
	\int dk\,\kappa_k |\chi_k(\omega)|^2 |g(k)|^2  =  2\mathrm{Re}[\mathcal{T}_{\rm pp}(\omega)].
\end{equation}
Including the cross terms,
\begin{multline}
	\int dk\,\kappa_k \left| \chi_k(\omega) \right|^2\left| G_k(\omega) \right|^2 = 2\mathrm{Re}\!\left[ \mathcal{T}_{\rm dd}(\omega) \right] \\
	{}+ 2 \left| \chi_M(\omega) \mathcal{T}_{\rm pd}(\omega) \right|^2 \mathrm{Re}\!\left[\mathcal{T}_{\rm pp}(\omega)\right] \\
	{}+ 2\mathrm{Re}\!\left[ \chi_M(\omega) \mathcal{T}_{\rm pd}(\omega) \left( \mathcal{T}_{\rm pd}^*(\omega) + \mathcal{T}_{\rm dp}(\omega) \right)  \right].
\end{multline}
Substituting $\chi_M$ gives $2\mathrm{Re}[\chi_M] = |\chi_M|^{2}\left( \Gamma_{\rm int} - 2\mathrm{Re}[\mathcal{T}_{\rm pp}] \right)$. The coefficient of $|\mathcal{T}_{\rm pd}|^{2}$ is thus $\Gamma_{\rm int}|\chi_M|^{2}$, and
\begin{multline}
	\int dk\,\kappa_k \left| \chi_k(\omega) \right|^2\left| G_k(\omega) \right|^2 = \Gamma_{\rm int}\left| \chi_M(\omega) \mathcal{T}_{\rm pd}(\omega) \right|^{2} \\
	{}+ 2\mathrm{Re}\!\left[ \mathcal{T}_{\rm dd}(\omega) + \chi_M(\omega) \mathcal{T}_{\rm pd}(\omega) \mathcal{T}_{\rm dp}(\omega) \right].
	\label{eq:Gkint}
\end{multline}
Inserting Eq.~\eqref{eq:Gkint} into Eq.~\eqref{eq:SN-gen} with $n_k\to n_{\rm w}(\omega)$, we obtain
\begin{multline}
	s_N(\omega) = \Gamma_{\rm int}\left( n_{\rm int}+1+n_{\rm w}(\omega)\right) \\
	\times \left| \chi_M(\omega) \mathcal{T}_{\rm pd}(\omega) \right|^{2} \\
	+ 2 n_{\rm w}(\omega)\,\mathrm{Re}\!\left[ \mathcal{T}_{\rm dd}(\omega) + \chi_M(\omega) \mathcal{T}_{\rm pd}(\omega) \mathcal{T}_{\rm dp}(\omega) \right].
	\label{eq:SN-app}
\end{multline}

\subsection{Noise commutator}
\label{app:response:comm}
In this subsection, we verify that the noise $\mathcal{N}$ preserves the commutator of the detector operator. The detector operator satisfies $[\tilde{m}_d(t), \tilde{m}_d^{\dagger}(t)] = 1$, and the drive enters as a $c$-number. Thus, the noise has to satisfy
\begin{equation}
	\int \frac{d\omega\,d\omega'}{4\pi^2}\,e^{-i(\omega + \omega')t} [\mathcal{N}(\omega), \mathcal{N}^{\dagger}(\omega')] \overset{!}{=} 1. \label{Ncomm:expect}
\end{equation}
Transforming the commutators of Eqs.~\eqref{eq:Nint} and \eqref{eq:Nwg}, we get
\begin{equation}
	\begin{aligned}
		\left[ N_{\rm int}(\omega),N_{\rm int}^{\dagger}(\omega') \right] &= 2\pi\Gamma_{\rm int}\,\delta(\omega+\omega'), \\
		\left[ N_{\rm wg}(k,\omega),N_{\rm wg}^{\dagger}(k',\omega') \right] &= 2\pi\kappa_k\,\delta(k-k')\delta(\omega+\omega').
	\end{aligned}
	\label{eq:Ncommw}
\end{equation}
The commutator of Eq.~\eqref{eq:calN} is then the computation of App.~\ref{app:response:spectrum} with $n_{\rm int}+1\to-1$ and $n_k\to1$, and no assumption on $n_k$ is needed. With Eq.~\eqref{eq:Gkint}, we find
\begin{multline}
	[\mathcal{N}(\omega), \mathcal{N}^{\dagger}(\omega')] = 2\pi\delta(\omega + \omega') \\
	\times \left[ -\Gamma_{\rm int} \left| \chi_M(\omega)\mathcal{T}_{\rm pd}(\omega) \right|^2 + \int dk\,\kappa_k \left| \chi_k(\omega) \right|^2\left| G_k(\omega) \right|^2 \right] \\
	= 4\pi\delta(\omega + \omega')\,\mathrm{Re}\left[ \mathcal{T}_{\rm dd}(\omega) + \chi_M(\omega) \mathcal{T}_{\rm pd}(\omega) \mathcal{T}_{\rm dp}(\omega) \right].
\end{multline}

It remains to integrate over frequency in Eq.~\eqref{Ncomm:expect}. The first integral is
\begin{equation}
	\int d\omega\,\mathrm{Re}[\mathcal{T}_{\rm dd}(\omega)] = \frac{1}{2} \int dk\,\kappa_k \int d\omega\,|\chi_k(\omega)|^2 |\Phi_d(k)|^2 = \pi,
	\label{eq:Psum}
\end{equation}
using $\int dk\,|\Phi_d(k)|^2 = 1$ and
\begin{equation}
	\int d\omega\,|\chi_k(\omega)|^2 = \frac{2\pi}{\kappa_k}.
	\label{eq:chinorm}
\end{equation}
At zero coupling, Eq.~\eqref{eq:Psum} is the whole commutator, in agreement with the normalization of Eq.~\eqref{eq:mobsnorm}.

The second integral is
\begin{equation}
	\int dk\,dk'\,g(k) g^*(k') \Phi_d^*(k)\Phi_d(k') \int d\omega\,\chi_M(\omega) \chi_k(\omega) \chi_{k'}(\omega).
	\label{eq:WVzero}
\end{equation}
As a function of $\omega$, $\chi_k(\omega)$ has its pole in the lower half-plane and falls off as $1/|\omega|$. Since the real part of the denominator of $\chi_k(\omega)$ is $\kappa_k/2+\mathrm{Im}\,\omega>0$ in the upper half-plane, $\mathcal{T}_{\rm pp}(\omega)$ of Eq.~\eqref{eq:Tdef} is holomorphic there. We call the antimagnon mode stable when $\Gamma_{\rm int}/2-i\omega-\mathcal{T}_{\rm pp}(\omega)$ has no zeros in the closed upper half-plane, such that $\chi_M(\omega)$ of Eq.~\eqref{eq:chiM} is holomorphic there. The lower half-plane, where $\mathcal{T}_{\rm pp}$ is not given by Eq.~\eqref{eq:Tdef} and $\chi_M$ need not be meromorphic, does not enter. For a stable mode, $\chi_M$ also falls off as $1/|\omega|$. Thus, the integrand in $\omega$ is holomorphic in the upper half-plane, and its integral over a large semicircle there vanishes. Closing the contour in the upper half-plane, we find that Eq.~\eqref{eq:WVzero} is zero, which gives
\begin{equation}
	\int \frac{d\omega}{\pi}\,\mathrm{Re}\left[ \mathcal{T}_{\rm dd}(\omega) + \chi_M(\omega) \mathcal{T}_{\rm pd}(\omega) \mathcal{T}_{\rm dp}(\omega) \right] = 1,
\end{equation}
as required by Eq.~\eqref{Ncomm:expect}.

\subsection{Response functions}
\label{app:response:functions}
In this subsection, we reduce the integrals of Eq.~\eqref{eq:Tdef} to sums over the propagating roots of the dispersion. The response and the noise contain integrals of the form
\begin{equation}
	\int dk\,\chi_k(\omega) F(k) e^{iks},
\end{equation}
where $F(k)$ is the Fourier transform of a function with compact support in $[-w,w]$, and $s$ is a displacement along the waveguide. By the Paley--Wiener theorem, the analytic continuation of $F(k)$ is holomorphic and grows at most exponentially, $|F(z)| \le C e^{w|\mathrm{Im}(z)|}$ for complex $z$. For $s > w$, $|F(z)e^{izs}| \le Ce^{-(s-w)\mathrm{Im}(z)}$ in the upper half-plane. The integral over a large contour in the upper half-plane vanishes, and we can write the integral in terms of the poles $z_j$ of $\chi_{z}(\omega)$ in that half-plane,
\begin{equation}
	\int dk\,\chi_k(\omega) F(k) e^{iks} = 2\pi i \sum_{\mathrm{Im}\,z_j>0} \frac{F(z_j) e^{iz_j s}}{\gamma'(z_j)/2 + i\omega'(z_j)}.
\end{equation}
For $s < -w$, we choose a contour in the lower half-plane, with the above sum running over $\mathrm{Im}\,z_j<0$. We assume that $\chi_{z}(\omega)$ decays as $|z| \rightarrow \infty$. This holds for $\omega_k \propto k^2$ at large wavevectors on the real axis, continued analytically. It also requires that $\kappa_k$ grows with $k$, which we expect on the real axis since dissipation is typically higher at higher wavevectors.

The poles near the real axis are approximated by the roots $k_j(\omega)$ of $\omega_k = \Omega + \omega$. To lowest order in the damping, the residues are $1/iv_j$, with $v_j = \left. d\omega_k/dk \right|_{k_j}$ the group velocity, and the poles lie at $z_j \approx k_j + i\kappa_j/2v_j$, with $\kappa_j \equiv \kappa_{k_j}$. Thus, the pole lies in the upper half-plane for $v_j>0$ and in the lower half-plane for $v_j<0$.

Roots far from the real axis correspond to evanescent waves inside the magnet. We assume that these decay on a length much shorter than the separations between the objects, such that $|\mathrm{Im}(z_j)s| \gg 1$ and $e^{iz_j s} \approx 0$ for such roots. Thus, they do not contribute.

A possible mathematical issue arises from the non-analyticity of the magnon dispersion $\omega_k$ near $k=0$, e.g., the square-root kink of a thin film~\cite{Kalinikos1986}. Such kinks appear due to the magnetostatic approximation where photons are ignored. Restoring the photons removes this non-analyticity but introduces new roots of the susceptibility $\chi_k$. Physically, the contribution of these roots to the magnon dynamics is negligible at micron length scales, and may contribute only at centimeter lengths, due to the high speed of light.

Keeping only the relevant poles as discussed above, the integral of Eq.~\eqref{eq:Iw} with $f(k)=F(k)e^{iks}$ is approximately
\begin{equation}
	\begin{aligned}
		\mathcal{I}_{\omega}\!\left[ F(k)e^{iks} \right] &\approx \sum_j\theta\!\left( v_j s \right)F(k_j)\,\Lambda_j(s, \omega), \\
		\Lambda_j(s,\omega) &\equiv \frac{2\pi}{\left| v_j \right|}\,e^{ik_js}\,e^{-\left| s \right|/\lambda_j},
	\end{aligned}
	\label{eq:peak}
\end{equation}
where $\lambda_j = 2|v_j|/\kappa_j$ is the decay length, and $k_j$, $v_j$, and $\kappa_j$ are functions of $\omega$.

The coupling $g(x)$ has compact support within $L$, the length of the particle, and $\phi_X(x)$ has support within $w_X$, where $X\in\{s,d\}$. Applying Eq.~\eqref{eq:peak}, the four off-diagonal members of Eq.~\eqref{eq:Tdef} are
\begin{equation}
	\begin{aligned}
		\mathcal{T}_{\rm sd} &\approx \sum_{v_j>0}\phi_{d,j}^{*}\,\phi_{s,j}\,\Lambda_j\!\left( x_s+x_d,\omega \right), && x_s + x_d > w_s + w_d, \\
		\mathcal{T}_{\rm pd} &\approx \sum_{v_j>0}g_j\,\phi_{d,j}^{*}\,\Lambda_j\!\left( x_d,\omega \right), && x_d > w_d + L, \\
		\mathcal{T}_{\rm dp} &\approx \sum_{v_j<0}g_j^{*}\,\phi_{d,j}\,\Lambda_j\!\left( -x_d,\omega \right), && x_d > w_d + L, \\
		\mathcal{T}_{\rm sp} &\approx \sum_{v_j>0}g_j^{*}\,\phi_{s,j}\,\Lambda_j\!\left( x_s,\omega \right), && x_s > w_s + L,
	\end{aligned}
	\label{eq:Toffdiag}
\end{equation}
writing $g_j \equiv g(k_j(\omega))$ and $\phi_{X,j} \equiv \phi_X(k_j(\omega))$.

The self-energy $\mathcal{T}_{\rm pp}$ carries no phase, so Eq.~\eqref{eq:peak} does not apply to it. We reduce it separately, by the substitution $\kappa_k\left| \chi_k(\omega) \right|^{2}\to2\pi\delta(\omega_k-\Omega-\omega)$ in its real part, $2\mathrm{Re}[\mathcal{T}_{\rm pp}(\omega)] = \int dk\,\kappa_k|\chi_k(\omega)|^{2}|g(k)|^{2}$. The substitution replaces, around each root $k_j$, a Lorentzian of half-width $1/\lambda_j$ in $k$ by a $\delta$ function, with $\lambda_j$ the decay length of Eq.~\eqref{eq:peak}. It holds when $g(k)$ is constant across this width, and when the dispersion is linear across it. Since $g(x)$ has support within $L$, $g(k)$ varies on the scale $1/L$. The first condition is thus $L\ll\lambda_j$. The second condition is valid nearly everywhere except for a small window of $\kappa_j$ at the band edge. We find $\mathrm{Re}[\mathcal{T}_{\rm pp}(\omega)] \approx \gamma_{\rm w}(\omega)/2$, where
\begin{equation}
	\gamma_{\rm w}(\omega) = 2\pi\sum_j \frac{|g_j(\omega)|^2}{|v_j(\omega)|},
	\label{eq:gammaw-app}
\end{equation}
a sum over the roots of $\omega_{k_j} = \Omega + \omega$.

The self-energy depends on $\omega$. Its real part, $\gamma_{\rm w}(\omega)/2$, varies on two frequency scales. Through $g_j$, it varies on $|v_j|/L$, since $g(k)$ varies on $1/L$. Through $v_j$, it varies on the distance of $\Omega+\omega$ from the band edge. The imaginary part is the Hilbert transform of the real part, and it varies on the same scales. We assume that $\Omega$ lies far from the band edge, such that both scales are large compared with $\gamma_{\rm w}$ and with the band of the response. We therefore evaluate $\mathcal{T}_{\rm pp}$ at the antimagnon frequency, $\omega = 0$. Its real part is $\gamma_{\rm w}/2$, with $\gamma_{\rm w} \equiv \gamma_{\rm w}(0)$, and the rate at the drive frequency is $\gamma_{\rm w}(\Delta)\approx\gamma_{\rm w}$. Its imaginary part is a constant shift, which we absorb into $\Omega$ as the shifts of the baths in Eq.~\eqref{eq:Lmarkov-app}. From here on, $\Omega$ is the antimagnon frequency renormalized by the waveguide, i.e., the frequency at which the resonance is observed. The antimagnon susceptibility is then
\begin{equation}
	\chi_M(\omega) = \frac{1}{\Gamma/2 - i\omega},
\end{equation}
with the net linewidth
\begin{equation}
	\Gamma = \Gamma_{\rm int} - \gamma_{\rm w} = \gamma_{\rm e} - \gamma_{\rm p} - \gamma_{\rm w}.
	\label{eq:Gamma-app}
\end{equation}

The integral $\mathcal{T}_{\rm dd}$ carries no phase either. We do not approximate $\mathcal{T}_{\rm dd}$ itself, since its principal value is not negligible in general. However, we do not need its imaginary part in the following. Its real part reduces by the same substitution, which here requires $w_d\ll\lambda_j$,
\begin{equation}
	2\mathrm{Re}[\mathcal{T}_{\rm dd}(\omega)] \approx 2\pi \sum_j \frac{|\phi_{d,j}|^2}{|v_j|}.
	\label{eq:Tdd}
\end{equation}

The response of Eq.~\eqref{eq:Gw} then contains the four off-diagonal terms of Eq.~\eqref{eq:Toffdiag}, valid for $x_X > w_X + L$.

\section{Selective source and detector}
\label{app:selective}

In this appendix, we evaluate the response and the noise of App.~\ref{app:response} for a source and a detector selective in wavevector, and derive the gain and the added noise of the amplified magnons, used in Sec.~\ref{sec:signal}.

\subsection{Wavevector selection}
\label{app:selective:branch}
In this subsection, we derive the gain and the noise spectral density at the detector. In App.~\ref{app:response}, $\phi_X$ is arbitrary apart from its finite support. We take the source and the detector to be selective in wavevector and matched to the drive. They address a single $k_0$ with $\omega_{k_0} = \Omega+\Delta$, and $\phi_X(k)$ is negligible far from $k_0$. We choose $k_0$ with a positive group velocity $v_0$, where $k_0$ itself may be positive or negative. We take the profiles uniform across their support, $\phi_X(x) = e^{ik_0x}/\sqrt{2w_X}$ for $|x|<w_X$ and zero otherwise, which satisfies $\int dx\,|\phi_X|^{2}=1$. Their transforms are
\begin{equation}
	\phi_X(k) = \sqrt{\frac{w_X}{\pi}}\ \mathrm{sinc}\left( w_X(k - k_0) \right),
	\label{eq:profile-app}
\end{equation}
where $X\in\{s,d\}$. By the Cauchy--Schwarz inequality, $|\phi_X(k_0)|^{2} \le (\int dx\,|\phi_X|)^{2}/2\pi \le w_X/\pi$ for any normalized profile with the same support, and the uniform profile reaches the bound. Selectivity requires $1/w_X \ll \left| k_0-k_j \right|$ for every other root of $\omega_k = \Omega+\Delta$. Under this condition, each sum in Eq.~\eqref{eq:Toffdiag} reduces to the single term at $k_0$. The exception is $\mathcal{T}_{\rm dp} = 0$, since the detector only reads a mode with positive group velocity.

The detector bounds the frequency integral. Linearizing $\omega_{k_j} = \Omega+\omega$ about $k_0$ gives $k_j(\omega) = k_0 + \left( \omega-\Delta \right)/v_0$, where $v_0>0$ is the group velocity at $k_0$, such that
\begin{equation}
	\phi_{X,0} = \sqrt{\frac{w_X}{\pi}}\ \mathrm{sinc}\left(\tau_X (\omega - \Delta)\right),
	\label{eq:tof-app}
\end{equation}
where $\tau_X = w_X/v_0$ is half the time of flight through the source or the detector.

At $\omega = \Delta$, the root is $k_0$. Inserting the single terms of Eq.~\eqref{eq:Toffdiag} into the response, we obtain
\begin{multline}
	G(\Delta) = \frac{2\sqrt{w_sw_d}}{v_0}\,e^{ik_0(x_s+x_d)}\,e^{-(x_s+x_d)/\lambda_0} \\
	{}\times\left[ 1 + \gamma_{{\rm w}0}\chi_M(\Delta) \right],
	\label{eq:GDelta}
\end{multline}
where $\lambda_0$ is the decay length at $k_0$, and $\gamma_{{\rm w}0} = 2\pi|g_0|^{2}/v_0$, with $g_0 \equiv g(k_0)$, is the $j=0$ term of $\gamma_{\rm w}(\Delta)$ in Eq.~\eqref{eq:gammaw-app}. We compare with the bare waveguide, which has the same source, detector, and pulse, and the pair coupling switched off, $g(k)=0$. Setting $g(k) = 0$ in $G$ leaves the bare response $G^0 = \mathcal{T}_{\rm sd}$, which is the prefactor above. With $\chi_M(\Delta) = (\Gamma/2 - i\Delta)^{-1}$ and the net linewidth $\Gamma$ of Eq.~\eqref{eq:Gamma-app}, the ratio $\mathcal{G}(\Delta) = G(\Delta)/G^0(\Delta)$ evaluates to the gain
\begin{equation}
	\mathcal{G}(\Delta) = 1 + \frac{\gamma_{\mathrm{w}0}}{\Gamma/2 - i\Delta}.
	\label{eq:calG-app}
\end{equation}
The gain--bandwidth product is
\begin{equation}
	(\mathcal{G}(0) - 1) \Gamma = 2\gamma_{\mathrm{w}0}.
	\label{eq:gbw-app}
\end{equation}
From Eq.~\eqref{eq:calG-app},
\begin{equation}
	\left| \mathcal{G}(\Delta)-1 \right|^{2} = \frac{\gamma_{{\rm w}0}^{2}}{\Gamma^{2}/4+\Delta^{2}},
\end{equation}
and the gain satisfies
\begin{equation}
	\left| \mathcal{G}(\Delta) \right|^{2} = \frac{\left| \Gamma/2-i\Delta+\gamma_{{\rm w}0} \right|^{2}}{\Gamma^{2}/4+\Delta^{2}} = \frac{\left( \Gamma/2+\gamma_{{\rm w}0} \right)^{2}+\Delta^{2}}{\Gamma^{2}/4+\Delta^{2}},
	\label{eq:Gsq}
\end{equation}
such that
\begin{equation}
	\left| \mathcal{G}(\Delta) \right|^{2}-1 = \frac{\gamma_{{\rm w}0}\left( \Gamma+\gamma_{{\rm w}0} \right)}{\Gamma^{2}/4+\Delta^{2}} = \left| \mathcal{G}(\Delta)-1 \right|^{2}\frac{\Gamma+\gamma_{{\rm w}0}}{\gamma_{{\rm w}0}}.
	\label{eq:Gminus}
\end{equation}

With the single root at $k_0$, Eq.~\eqref{eq:Tdd} gives
\begin{equation}
	\begin{aligned}
		2\mathrm{Re}\!\left[ \mathcal{T}_{\rm dd}(\omega) \right] &\approx \frac{2\pi\left| \phi_{d,0} \right|^{2}}{v_0} \\
		&= 2\tau_d\,\mathrm{sinc}^{2}\!\left( \tau_d(\omega-\Delta) \right),
	\end{aligned}
	\label{eq:Tddsel}
\end{equation}
which satisfies $\int(d\omega/2\pi)\,2\mathrm{Re}[\mathcal{T}_{\rm dd}(\omega)] = 1$ and $2\mathrm{Re}[\mathcal{T}_{\rm dd}(\Delta)] = 2\tau_d$. Similarly, the single term of $\mathcal{T}_{\rm pd}$ gives $|\mathcal{T}_{\rm pd}(\omega)|^{2} = 2\gamma_{{\rm w}0}\mathrm{Re}[\mathcal{T}_{\rm dd}(\omega)]\,e^{-2x_d/\lambda_0}$, where we neglect the variation of $g_j$ and $\lambda_j$ across the width $\tau_d^{-1}$ of $\mathrm{Re}[\mathcal{T}_{\rm dd}]$. Since $g(k)$ varies on the scale $1/L$, this requires $L\ll w_d$. With $\mathcal{T}_{\rm dp}=0$ and $\gamma_{{\rm w}0}\chi_M(\omega) = \mathcal{G}(\omega)-1$, the noise spectral density of Eq.~\eqref{eq:SN-app} becomes
\begin{multline}
	s_N(\omega) = 2\mathrm{Re}\!\left[ \mathcal{T}_{\rm dd}(\omega) \right]\left[ n_{\rm w}(\omega) + \right. \\ \left. \left| \mathcal{G}(\omega)-1 \right|^{2}\frac{\Gamma_{\rm int}}{\gamma_{{\rm w}0}} \left( n_{\rm int}+1+n_{\rm w}(\omega) \right) e^{-2x_d/\lambda_0} \right],
	\label{eq:sNselected}
\end{multline}
where $\Gamma_{\rm int}$ is the intrinsic rate and $n_{\rm int}$ the intrinsic occupation of Eq.~\eqref{eq:nint-app}, and $n_{\rm w}(\omega) = n_B(\Omega+\omega,T_{\rm w})$ is the thermal occupation of the waveguide at the frequency $\Omega+\omega$ (App.~\ref{app:response:spectrum}).

\subsection{Measured magnon number}
\label{app:selective:measured}
In this subsection, we count the magnons that the pulse excites, and we derive the commutator, the signal, and the noise of the measured mode $m_{\rm obs}$.

With the pair coupling switched off, $g(k)=0$, and without the damping of the waveguide, Eq.~\eqref{eq:mkeom} gives the amplitude at the end of the pulse,
\begin{equation}
	\braket{\tilde m(k,t_{\rm in})} = -i\mathcal{E}\,\Phi_s(k)\,e^{-i(\omega_k-\Omega)t_{\rm in}}\,\Pi(\omega_k-\Omega-\Delta),
\end{equation}
with $\Pi$ of Eq.~\eqref{eq:Pi}. The number of magnons that the pulse excites is
\begin{multline}
	\int dk\,\left| \braket{\tilde m(k,t_{\rm in})} \right|^{2} \\
	= \left| \mathcal{E} \right|^{2}\int dk\,\left| \phi_s(k) \right|^{2}\left| \Pi(\omega_k-\Omega-\Delta) \right|^{2}.
\end{multline}
As a function of $\omega_k$, $|\Pi|^{2}$ has the width $1/t_{\rm in}$ and the area $\int d\omega\,|\Pi(\omega)|^{2} = 2\pi t_{\rm in}$. The profile $|\phi_s(k)|^{2}$ varies on the scale $1/w_s$, i.e., on $\tau_s^{-1}$ in frequency. Thus, for $t_{\rm in}\gg\tau_s$, $|\Pi(\omega_k-\Omega-\Delta)|^{2}\to2\pi t_{\rm in}\delta(\omega_k-\Omega-\Delta)$. With the single root at $k_0$ and $|\phi_{s,0}|^{2} = w_s/\pi$, the integral is $2\pi|\mathcal{E}|^{2}t_{\rm in}|\phi_{s,0}|^{2}/v_0$. Thus, the pulse excites
\begin{equation}
	N_{\rm in} = 2\tau_s\left| \mathcal{E} \right|^{2}t_{\rm in}
	\label{eq:Nin}
\end{equation}
magnons, with $\tau_s = w_s/v_0$. With the damping of the waveguide, and for $w_s\ll\lambda_0$, $N_{\rm in}$ counts the magnons as they are excited, at the rate $2\tau_s|\mathcal{E}|^{2}$, and each decays at the rate $\kappa_0$ thereafter.

The detector measures $\tilde m_d(t)$ for $0<t<t_{\rm in}$, and we take its component at the drive frequency,
\begin{equation}
	m_{\rm obs} = \mathfrak{N}\int_0^{t_{\rm in}}dt\,e^{i\Delta t}\,\tilde m_d(t),
	\label{eq:mobsmeas-app}
\end{equation}
where the real constant $\mathfrak{N}$ is fixed by $[m_{\rm obs},m_{\rm obs}^{\dagger}]=1$. The signal reaches the detector delayed by the propagation time $(x_s+x_d)/v_0$. A measurement delayed by the same time would cancel the propagation phase of $G$ to linear order in $\omega-\Delta$. We neglect the delay. Inserting $\tilde m_d(t) = \int(d\omega/2\pi)\,e^{-i\omega t}\tilde m_d(\omega)$ into Eq.~\eqref{eq:mobsmeas-app}, the time integral is $\int_0^{t_{\rm in}}dt\,e^{i(\Delta-\omega)t} = \Pi^{*}(\omega-\Delta)$, such that
\begin{equation}
	m_{\rm obs} = \mathfrak{N}\int\frac{d\omega}{2\pi}\,\Pi^{*}(\omega-\Delta)\,\tilde m_d(\omega).
\end{equation}

The drive is a $c$-number, and the commutator of $\tilde m_d(\omega)$ is that of $\mathcal{N}(\omega)$ (App.~\ref{app:response:comm}). With $\mathcal{T}_{\rm dp} = 0$, it is $4\pi\delta(\omega+\omega')\mathrm{Re}[\mathcal{T}_{\rm dd}(\omega)]$, with $\mathcal{T}_{\rm dd}$ of Eq.~\eqref{eq:Tddsel}, with or without the particle. Thus,
\begin{equation}
	\left[ m_{\rm obs},m_{\rm obs}^{\dagger} \right] = \mathfrak{N}^{2}\int\frac{d\omega}{2\pi}\,\left| \Pi(\omega-\Delta) \right|^{2}\,2\mathrm{Re}\!\left[ \mathcal{T}_{\rm dd}(\omega) \right].
\end{equation}
The real part of $\mathcal{T}_{\rm dd}$ varies on the scale $\tau_d^{-1}$. For $t_{\rm in}\gg\tau_d$, it is flat across $|\Pi|^{2}$, and the substitution $|\Pi(\omega-\Delta)|^{2}\to2\pi t_{\rm in}\delta(\omega-\Delta)$ gives $[m_{\rm obs},m_{\rm obs}^{\dagger}] = 2\mathfrak{N}^{2}t_{\rm in}\mathrm{Re}[\mathcal{T}_{\rm dd}(\Delta)]$. Setting it to one gives $\mathfrak{N}^{2} = 1/(2t_{\rm in}\mathrm{Re}[\mathcal{T}_{\rm dd}(\Delta)]) = 1/(2\tau_d t_{\rm in})$, the same with and without the particle.

Inserting Eq.~\eqref{eq:mdw}, the mean of $m_{\rm obs}$ is
\begin{equation}
	\braket{m_{\rm obs}} = -i\mathfrak{N}\mathcal{E}\int\frac{d\omega}{2\pi}\,\left| \Pi(\omega-\Delta) \right|^{2}G(\omega).
\end{equation}
The response $G$ varies on the scale $\Gamma$ through $\chi_M$, on $\tau_s^{-1}$ and $\tau_d^{-1}$ through the profiles, and on $v_0/(x_s+x_d)$ through the propagation phases of Eq.~\eqref{eq:Toffdiag}. For $t_{\rm in}$ long compared with the inverse of each scale, $G$ is flat across $|\Pi|^{2}$, up to corrections of the order of the relative weight $1/(t_{\rm in}\times{\rm scale})$ of the tails of $|\Pi|^{2}$. Thus, $\braket{m_{\rm obs}} = -i\mathfrak{N}\mathcal{E}t_{\rm in}G(\Delta)$. The noise has zero mean, and the observed magnon number is
\begin{multline}
	S_m \equiv \braket{m_{\rm obs}^{\dagger}m_{\rm obs}} = \mathfrak{N}^{2}\left| \mathcal{E} \right|^{2}t_{\rm in}^{2}\left| G(\Delta) \right|^{2} \\
	{}+ \mathfrak{N}^{2}\int\frac{d\omega}{2\pi}\,\left| \Pi(\omega-\Delta) \right|^{2}s_N(\omega).
\end{multline}
The noise spectral density varies on the scales $\Gamma$ and $\tau_d^{-1}$. Under the same conditions, it is flat across $|\Pi|^{2}$, and we obtain
\begin{equation}
	S_m = \mathfrak{N}^{2}\left| \mathcal{E} \right|^{2}t_{\rm in}^{2}\left| G(\Delta) \right|^{2} + S_N,
	\label{eq:structure-app}
\end{equation}
where
\begin{equation}
	S_N = \mathfrak{N}^{2}t_{\rm in}\,s_N(\Delta)
	\label{eq:Sm-app}
\end{equation}
is the number of noise magnons in $m_{\rm obs}$. For the bare waveguide, the prefactor $G^0$ of Eq.~\eqref{eq:GDelta} gives $|G^0(\Delta)|^{2} = 4\tau_s\tau_d\,e^{-2(x_s+x_d)/\lambda_0}$. With $\mathfrak{N}^{2} = 1/(2\tau_d t_{\rm in})$ and Eq.~\eqref{eq:Nin}, the signal term is then $N_{\rm in}e^{-2(x_s+x_d)/\lambda_0}$.

Inserting Eq.~\eqref{eq:sNselected} at $\omega=\Delta$ into Eq.~\eqref{eq:Sm-app}, with $\mathfrak{N}^{2}t_{\rm in} = 1/2\mathrm{Re}[\mathcal{T}_{\rm dd}(\Delta)] = 1/2\tau_d$, we find $S_N = n_{\rm w}+\mathcal{S}_N$, with $n_{\rm w} \equiv n_{\rm w}(\Delta)$ and
\begin{equation}
	\mathcal{S}_N = \left| \mathcal{G}(\Delta)-1 \right|^{2}\frac{\Gamma_{\rm int}}{\gamma_{{\rm w}0}}\left( n_{\rm int}+1+n_{\rm w} \right)e^{-2x_d/\lambda_0}.
	\label{eq:calSNgain}
\end{equation}
For the bare waveguide, $g(k)=0$, $\mathcal{G}=1$, and $\mathcal{S}_N$ vanishes, such that its noise is $S_N^0 = n_{\rm w}$. Thus, $\mathcal{S}_N = S_N - S_N^0$ is the added noise. Since $\Gamma_{\rm int} = \Gamma+\gamma_{\rm w}$ [see Eq.~\eqref{eq:Gamma-app}], with $\Gamma>0$ for a stable mode, it is nonnegative. With $|\mathcal{G}(\Delta)-1|^{2}$ of App.~\ref{app:selective:branch}, Eq.~\eqref{eq:calSNgain} reads
\begin{equation}
	\mathcal{S}_N = \frac{\gamma_{{\rm w}0}\Gamma_{\rm int}\left( n_{\rm int}+1+n_{\rm w} \right)}{\Gamma^{2}/4+\Delta^{2}}\,e^{-2x_d/\lambda_0},
	\label{eq:calSNGamma}
\end{equation}
a Lorentzian in $\Delta$ of half-width $\Gamma/2$.

\section{Sensitivity gain}
\label{app:snr}

In this appendix, we derive the antimagnon number and the figures of merit of Sec.~\ref{sec:snr}, for the selective source and detector of App.~\ref{app:selective}.

\subsection{Antimagnon number}
\label{app:snr:number}
In this subsection, we derive the antimagnon number of Sec.~\ref{sec:snr:numbers}, which sets the linearization floor. The noise has zero mean, and the drive is a $c$-number. Thus, the antimagnon number during the pulse is the sum of a thermal part $N_{\rm AM}^{\rm th}$, which comes from the noise, and a coherent part $N_{\rm AM}^{\rm coh} = |\braket{\tilde M}|^{2}$, which comes from the drive.

The thermal part follows from the noise terms of Eq.~\eqref{eq:Mw}, which contain the intrinsic noise $N_{\rm int}$ and the noise $N_{\rm wg}$ of the waveguide. The two are uncorrelated. With their correlators in Eqs.~\eqref{eq:Nint} and \eqref{eq:Nwg}, the stationary correlator of the noise part is
\begin{multline}
	\braket{\tilde M(\omega')\tilde M^{\dagger}(\omega)}_{\rm noise} = 2\pi\delta(\omega+\omega')\left| \chi_M(\omega) \right|^{2} \\
	\times\left[ \Gamma_{\rm int}\left( n_{\rm int}+1 \right) + \int dk\,\kappa_k n_k\left| \chi_k(\omega) \right|^{2}\left| g(k) \right|^{2} \right].
\end{multline}
We replace $n_k$ by $n_{\rm w}(\omega)$, as in App.~\ref{app:response:spectrum}. The integral over $k$ is then $n_{\rm w}(\omega)$ times $2\mathrm{Re}[\mathcal{T}_{\rm pp}]$, which is $\gamma_{\rm w}$ by App.~\ref{app:response:functions}. We choose $\mu_s$ such that $\Gamma\ll\Omega$. As for the Bose function in App.~\ref{app:pbath}, $n_{\rm w}(\omega)$ is then flat across the width $\Gamma$ of $|\chi_M|^{2}$, and we evaluate it at $\omega=0$. The frequency integral of $|\chi_M|^{2}$ is $2\pi/\Gamma$, and the equal-time correlator becomes
\begin{equation}
	\braket{\tilde M\tilde M^{\dagger}}_{\rm noise} = \frac{\Gamma_{\rm int}\left( n_{\rm int}+1 \right)+\gamma_{\rm w}n_{\rm w}(0)}{\Gamma}.
\end{equation}
Using the commutator $[\tilde M,\tilde M^{\dagger}] = 1$, we get the thermal part
\begin{equation}
	N_{\rm AM}^{\rm th} = \frac{\Gamma_{\rm int}n_{\rm int}+\gamma_{\rm w}\left( n_{\rm w}(0)+1 \right)}{\Gamma}.
	\label{eq:NAMth}
\end{equation}
At zero temperature, the occupations $n_{\rm e}$, $n_{\rm p}$, and $n_{\rm w}(0)$ vanish. Eq.~\eqref{eq:nint-app} then gives $\Gamma_{\rm int}n_{\rm int} = \gamma_{\rm p}$, and Eq.~\eqref{eq:NAMth} becomes $N_{\rm AM}^{\rm th} \rightarrow (\gamma_{\rm p}+\gamma_{\rm w})/\Gamma$.

The coherent part follows from the mean of Eq.~\eqref{eq:Mw},
\begin{equation}
	\braket{\tilde M^{\dagger}(\omega)} = \mathcal{E}\,\Pi(\omega-\Delta)\,\chi_M(\omega)\mathcal{T}_{\rm sp}(\omega).
\end{equation}
We evaluate it inside the pulse, away from its edges by more than the response times of App.~\ref{app:selective:measured}. There, $\chi_M\mathcal{T}_{\rm sp}$ is flat across the spectrum $\Pi(\omega-\Delta)$ of the pulse, whose inverse transform is $e^{-i\Delta t}$. Thus, $N_{\rm AM}^{\rm coh} = |\mathcal{E}\chi_M(\Delta)\mathcal{T}_{\rm sp}(\Delta)|^{2}$. At $\omega=\Delta$, $\mathcal{T}_{\rm sp}$ reduces to the single term of Eq.~\eqref{eq:Toffdiag} at $k_0$, as $\mathcal{T}_{\rm pd}$ does in App.~\ref{app:selective:branch}. Its square is $2\tau_s\gamma_{{\rm w}0}$ times the attenuation $e^{-2x_s/\lambda_0}$ from the source to the particle. With $\gamma_{{\rm w}0}\chi_M(\Delta) = \mathcal{G}(\Delta)-1$ from App.~\ref{app:selective:branch} and $N_{\rm in}$ of Eq.~\eqref{eq:Nin}, we get
\begin{equation}
	N_{\rm AM}^{\rm coh} = \left| \mathcal{G}(\Delta)-1 \right|^{2}\frac{N_{\rm in}}{\gamma_{{\rm w}0}t_{\rm in}}\,e^{-2x_s/\lambda_0}.
	\label{eq:NAMcoh}
\end{equation}

\subsection{SNR improvement}
\label{app:snr:improve}
In this subsection, we derive the results of Sec.~\ref{sec:snr:improve}. We assume that the detector adds $S_{\rm det}$ magnons to its reading, independent of the field it reads. The noise in $m_{\rm obs}$ is then the noise $S_N = n_{\rm w}+\mathcal{S}_N$ of App.~\ref{app:selective:measured} plus $S_{\rm det}$, and the SNR is
\begin{equation}
	\mathcal{R} = \frac{ \mathfrak{N}^{2}|\mathcal{E}|^{2}t_{\rm in}^{2}|G(\Delta)|^{2} }{n_{\rm w}+\mathcal{S}_N+S_{\rm det}}.
\end{equation}
The bare waveguide of App.~\ref{app:selective:branch} has the response $G^0(\Delta)$, and $G(\Delta) = \mathcal{G}(\Delta)G^0(\Delta)$. The signal term is thus $|\mathcal{G}(\Delta)|^{2}$ times that of the bare waveguide, which is $N_{\rm in}e^{-2(x_s+x_d)/\lambda_0}$ (App.~\ref{app:selective:measured}). This gives
\begin{equation}
	\mathcal{R} = \frac{\left| \mathcal{G}(\Delta) \right|^{2}N_{\rm in}\,e^{-2(x_s+x_d)/\lambda_0}}{n_{\rm w}+\mathcal{S}_N+S_{\rm det}}.
	\label{eq:SNR-app}
\end{equation}
The bare waveguide read by the same detector has $\mathcal{G}=1$ and $\mathcal{S}_N=0$, and Eq.~\eqref{eq:SNR-app} gives its SNR $\mathcal{R}^0$. Dividing the two, we get
\begin{equation}
	\frac{\mathcal{R}}{\mathcal{R}^0} = \frac{\left| \mathcal{G}(\Delta) \right|^{2}\left( n_{\rm w}+S_{\rm det} \right)}{n_{\rm w}+\mathcal{S}_N+S_{\rm det}}.
	\label{eq:Rratio-app}
\end{equation}
Thus, the particle improves the SNR, $\mathcal{R}>\mathcal{R}^0$, for
\begin{equation}
	\mathcal{S}_N < \left( \left| \mathcal{G}(\Delta) \right|^{2}-1 \right)\left( n_{\rm w}+S_{\rm det} \right).
	\label{eq:improve-app}
\end{equation}

We assume $x_d\ll\lambda_0$, as in Sec.~\ref{sec:snr:numbers}, such that the attenuation in Eq.~\eqref{eq:calSNGamma} is one. We insert the gain of Eq.~\eqref{eq:Gminus} and the added noise of Eq.~\eqref{eq:calSNGamma} into Eq.~\eqref{eq:Rratio-app}, and replace $\Gamma$ by $\Gamma_{\rm int}-\gamma_{\rm w}$ [see Eq.~\eqref{eq:Gamma-app}] in the numerator. This gives
\begin{multline}
	\frac{\mathcal{R}}{\mathcal{R}^0}-1 = \\
	\frac{\gamma_{{\rm w}0}[ \Gamma_{\rm int}( S_{\rm det}-n_{\rm int}-1 )-( \gamma_{\rm w}-\gamma_{{\rm w}0} )( n_{\rm w}+S_{\rm det} ) ]}{( \Gamma^{2}/4+\Delta^{2} )( n_{\rm w}+S_{\rm det} )+\gamma_{{\rm w}0}\Gamma_{\rm int}( n_{\rm int}+1+n_{\rm w} )}.
	\label{eq:Rratiodet-app}
\end{multline}

We neglect the dependence of $n_{\rm w}$ on $\Delta$, which is weak for $|\Delta|\ll\Omega$. The numerator of Eq.~\eqref{eq:Rratiodet-app} is then independent of $\Delta$, and $\mathcal{R}/\mathcal{R}^0-1$ is a Lorentzian in $\Delta$ with the half-width
\begin{equation}
	\left[ \frac{\Gamma^{2}}{4}+\frac{\gamma_{{\rm w}0}\Gamma_{\rm int}\left( n_{\rm int}+1+n_{\rm w} \right)}{n_{\rm w}+S_{\rm det}} \right]^{1/2},
\end{equation}
which exceeds the half-width $\Gamma/2$ of the gain.

The denominator of Eq.~\eqref{eq:Rratiodet-app} is positive, and the particle improves the SNR when the numerator is positive. The intrinsic rate $\Gamma_{\rm int} = \Gamma+\gamma_{\rm w}$ is positive for a stable mode. The collected rate $\gamma_{{\rm w}0}$ is one of the nonnegative terms of $\gamma_{\rm w}$ in Eq.~\eqref{eq:gammaw-app}, such that $\gamma_{\rm w}\ge\gamma_{{\rm w}0}$. Thus, a positive numerator requires $S_{\rm det}>n_{\rm int}+1$.

We assume $n_{\rm int}\gg1$, and neglect the one in $n_{\rm int}+1$. By Eq.~\eqref{eq:nint-app}, $n_{\rm int}$ exceeds $n_{\rm e}$, such that the assumption holds for $k_BT_{\rm e}\gg\hbar(\mu_s-\Omega)$. The numerator of Eq.~\eqref{eq:Rratiodet-app} is then positive for
\begin{equation}
	\Gamma > \gamma_{{\rm w}0}\left( \frac{S_c}{S_{\rm det}}-1 \right),
	\label{eq:useclassical-app}
\end{equation}
where
\begin{equation}
	\gamma_{{\rm w}0}S_c = \Gamma_{\rm int}n_{\rm int}+(\gamma_{\rm w}-\gamma_{{\rm w}0})n_{\rm w}
\end{equation}
is the noise rate that the particle receives from its two baths and from the waveguide modes that the detector does not collect.

\subsection{Magnon numbers}
\label{app:snr:nstar}
In this subsection, we derive the results of Sec.~\ref{sec:snr:nstar}. The number $N^{*}$ of input magnons needed for unity SNR is the value of $N_{\rm in}$ at which $\mathcal{R}=1$, and $N^{*}_0$ is its value for the bare waveguide. We work on resonance, $\Delta=0$. We assume $x_s+x_d\ll\lambda_0$, as in Sec.~\ref{sec:snr:numbers}, such that the attenuations in Eqs.~\eqref{eq:calSNGamma} and \eqref{eq:SNR-app} are one.

Setting $\mathcal{R}=1$ in Eq.~\eqref{eq:SNR-app}, we find that $N^{*}$ is the noise $n_{\rm w}+\mathcal{S}_N+S_{\rm det}$ at the detector divided by the gain $|\mathcal{G}(0)|^{2}$. We insert the added noise of Eq.~\eqref{eq:calSNGamma} at $\Delta=0$, and the gain $\mathcal{G}(0) = 1+2\gamma_{{\rm w}0}/\Gamma$ of Eq.~\eqref{eq:calG-app}. This gives
\begin{equation}
	N^{*} = \frac{4\gamma_{{\rm w}0}\Gamma_{\rm int}\left( n_{\rm int}+1+n_{\rm w} \right) + \Gamma^{2}\left( n_{\rm w}+S_{\rm det} \right)}{\left( \Gamma+2\gamma_{{\rm w}0} \right)^{2}}.
	\label{eq:Nstar-app}
\end{equation}
For the bare waveguide, $\mathcal{G}=1$ and $\mathcal{S}_N=0$, such that $N^{*}_0 = n_{\rm w}+S_{\rm det}$.

A lower bound on $N^{*}$ follows from lower bounds on the terms of the numerator of Eq.~\eqref{eq:Nstar-app}. By Eq.~\eqref{eq:Gamma-app}, $\Gamma_{\rm int} = \Gamma+\gamma_{\rm w}$, which is at least $\Gamma+\gamma_{{\rm w}0}$. The occupations satisfy $n_{\rm int}+1+n_{\rm w}\ge1$ and $n_{\rm w}\ge0$. With these bounds, the numerator is at least the denominator $(\Gamma+2\gamma_{{\rm w}0})^{2}$ plus $\Gamma^{2}(S_{\rm det}-1)$. Thus,
\begin{equation}
	N^{*} \ge 1+\frac{\Gamma^{2}\left( S_{\rm det}-1 \right)}{\left( \Gamma+2\gamma_{{\rm w}0} \right)^{2}},
	\label{eq:Nbound}
\end{equation}
which exceeds one for $S_{\rm det}>1$, at any temperature.

If $\mu_s$ is lowered towards the threshold, such that $\Gamma\to0$, Eq.~\eqref{eq:Gamma-app} gives $\Gamma_{\rm int}\to\gamma_{\rm w}$. The second term in the numerator of Eq.~\eqref{eq:Nstar-app} vanishes as $\Gamma^{2}$, and $N^{*}$ tends to
\begin{equation}
	N^{*}_{\infty} = \frac{\gamma_{\rm w}}{\gamma_{{\rm w}0}}\left( n_{\rm int}+1+n_{\rm w} \right),
	\label{eq:Ninf-app}
\end{equation}
with $n_{\rm int}$ at the threshold. Thus, close to the threshold, the particle lowers $N^{*}$ below $N^{*}_0$ for $S_{\rm det}>N^{*}_{\infty}-n_{\rm w}$.

At zero temperature, the occupations $n_{\rm e}$, $n_{\rm p}$, and $n_{\rm w}$ vanish, and Eq.~\eqref{eq:nint-app} gives $\Gamma_{\rm int}(n_{\rm int}+1) = \gamma_{\rm e}$. Since $\Gamma_{\rm int} = \gamma_{\rm w}$ at the threshold, Eq.~\eqref{eq:Ninf-app} becomes $N^{*}_{\infty} = \gamma_{\rm e}/\gamma_{{\rm w}0}$. At the threshold, Eq.~\eqref{eq:Gamma-app} also gives $\gamma_{\rm e} = \gamma_{\rm w}+\gamma_{\rm p}$, such that
\begin{equation}
	N^{*}_{\infty} = \frac{\gamma_{\rm w}+\gamma_{\rm p}}{\gamma_{{\rm w}0}}.
\end{equation}

\bibliographystyle{apsrev4-2}
\bibliography{References}

\end{document}